\pdfoutput=1
\PassOptionsToPackage{usenames,dvipsnames}{xcolor}
\documentclass[runningheads]{llncs}
\usepackage[T1]{fontenc}
\usepackage{lmodern}
\usepackage[utf8]{inputenc}
\usepackage{amsmath,amssymb,mathtools}   %
\usepackage{wrapfig}
\usepackage{proof}
\usepackage{booktabs}
\usepackage{array}
\usepackage{tabularx}
\usepackage{ragged2e}
\usepackage{microtype}
\usepackage{needspace}
\usepackage{placeins}
\usepackage{multirow}
\usepackage{enumitem}
\usepackage{xcolor}
\usepackage{listings}
\usepackage{tikz}
\usepackage{graphicx}
\usepackage{adjustbox}
\usepackage{caption}
\usepackage{subcaption}
\usepackage{cite}
\usepackage{pifont}
\usepackage{url}
\usepackage[disable]{todonotes}
\usepackage[]{hyperref} %
\usetikzlibrary{arrows.meta,positioning,calc}
\renewenvironment{proof}[1][Proof]{\par\noindent\textit{#1.}\ \ignorespaces}%
  {\unskip\nobreak\hfil\penalty50\hskip2em\hbox{}\nobreak\qed\par}

\definecolor{revisionpurple}{RGB}{128,0,128}
\newif\ifmarkrev
\ifdefined\ShowRevisionMarks\markrevtrue\fi
\ifmarkrev
  \newcommand{\revc}[1]{{\color{blue}\relax#1}}

\else
  \newcommand{\revc}[1]{{#1}}

\fi

\lstdefinestyle{core}{
  basicstyle=\ttfamily\scriptsize,
  columns=fullflexible,
  keepspaces=true,
  showstringspaces=false,
  breaklines=true,
  frame=single,
  framerule=0.2pt,
  xleftmargin=0.3em,
  xrightmargin=0.3em,
  aboveskip=0.4em,
  belowskip=0.4em
}

\newcommand{\po}{\mathtt{po}}
\newcommand{\rf}{\mathtt{rf}}
\newcommand{\co}{\mathtt{co}}
\newcommand{\fr}{\mathtt{fr}}
\newcommand{\addr}{\mathtt{addr}}
\newcommand{\data}{\mathtt{data}}
\newcommand{\ctrl}{\mathtt{ctrl}}
\newcommand{\tfo}{\mathtt{tfo}}
\newcommand{\rfx}{\mathtt{rfx}}
\newcommand{\cox}{\mathtt{cox}}
\newcommand{\frx}{\mathtt{frx}}

\newcommand{\MemEvt}{\mathit{MemEvt}}
\newcommand{\BrEvt}{\mathit{BrEvt}}
\newcommand{\Exec}[3]{\mathit{Exec}_{#1,#2}(#3)}
\newcommand{\RegSrc}{\mathit{RegSrc}}
\newcommand{\CtrlCtx}{\mathit{CtrlCtx}}
\newcommand{\src}{\mathit{src}}

\newcommand{\Graph}{\mathcal{G}}
\newcommand{\LCM}{\mathcal{L}}
\newcommand{\TypeEnv}{\Gamma}
\newcommand{\Facts}{\Phi}

\newcommand{\Low}{\mathbf{L}}
\newcommand{\High}{\mathbf{H}}
\newcommand{\join}{\sqcup}
\newcommand{\bigjoin}{\bigsqcup}
\newcommand{\ty}[2]{\langle #1,#2\rangle}
\newcommand{\LL}{\ty{\Low}{\Low}}
\newcommand{\LH}{\ty{\Low}{\High}}
\newcommand{\HH}{\ty{\High}{\High}}

\newcommand{\SemA}{\mathrm{A}}
\newcommand{\SemT}{\mathrm{T}}
\newcommand{\SemX}{x}
\newcommand{\pA}[1]{\pi_{\SemA}(#1)}
\newcommand{\pT}[1]{\pi_{\SemT}(#1)}

\newcommand{\Ty}{\mathit{Ty}}
\newcommand{\stable}{\mathit{stable}}
\newcommand{\AddrTy}{\mathit{AddrTy}}
\newcommand{\DataTy}{\mathit{DataTy}}
\newcommand{\PredTy}{\mathit{PredTy}}
\newcommand{\CtrlTy}{\mathit{CtrlTy}}
\newcommand{\LeakTy}{\mathit{LeakTy}}
\newcommand{\Refine}{\mathit{Refine}}
\newcommand{\ObsTy}{\mathit{ObsTy}}
\newcommand{\ObsSet}{\mathit{ObsSet}}
\newcommand{\BaseVal}{\mathit{BaseVal}}
\newcommand{\BaseAddr}{\mathit{BaseAddr}}
\newcommand{\view}{\mathit{view}}

\newcommand{\ValObs}{\mathit{ValObs}}
\newcommand{\AddrObs}{\mathit{AddrObs}}
\newcommand{\StoreObs}{\mathit{StoreObs}}
\newcommand{\PredObs}{\mathit{PredObs}}
\newcommand{\CtrlObs}{\mathit{CtrlObs}}
\newcommand{\TxObs}{\mathit{TxObs}}
\newcommand{\LatObs}{\mathit{LatObs}}

\newcommand{\AddrTx}{\mathit{AddrTx}}
\newcommand{\DataTx}{\mathit{DataTx}}
\newcommand{\CtrlTx}{\mathit{CtrlTx}}

\title{Leakage Containment by Typing}
\titlerunning{Leakage Containment by Typing}
\author{Hamed Nemati}
\authorrunning{Hamed Nemati}
\institute{KTH Royal Institute of Technology \\ \email{hnnemati@kth.se}}

\begin{document}
\maketitle

\begin{abstract}
Microarchitectural leakage analyses are typically developed channel by
channel: each new attack motivates a new operational semantics and a new
type discipline. Leakage containment models (LCMs) offer a cleaner
decomposition. They are axiomatic hardware-software contracts, expressed as
execution-graph predicates, that describe \emph{which} target executions and
observer-visible leakage patterns are admissible on a given
microarchitecture. What such models do not provide is a reusable account of
\emph{what} confidential information those graph patterns carry.

We present a type system formulated over axiomatic (LCM-style) semantics:
the confidentiality assigned to an observation depends on the values that
flow along the graph's value-carrying relations, not merely on instruction
syntax. A source-to-graph front-end eliminates registers via def-use
analysis, producing event-event edges over the same graphs the LCM-style
contract manipulates. A two-layer typing discipline then operates on those
graphs: event-typing rules propagate confidentiality along value-carrying
edges (architectural reads-from $\rf$ and data dependence $\data$, and
the target-only microarchitectural reads-from $\rfx$), while
observation-typing rules lift event types to the quantities an observer can
actually distinguish, e.g., effective addresses, branch predicates, control
contexts, and exported witnesses. Channel-specific modeling is
confined to the axiomatic layer and observer interface, i.e., the typing
calculus is invariant. A modular refinement interface allows soundly
lowering target observation types without touching the event rules. We
prove a conditional-noninterference theorem over execution-graph families
and showcase the framework on Spectre-v1 (with SLH), -v4,-RSB and data-dependent latency leak.
We additionally mechanize the calculus and its soundness proof in Isabelle/HOL and implement the analysis as an LLVM pass.
\end{abstract}

\section{Introduction}
\label{sec:intro}

Microarchitectural leakage is now a first-class software-security concern~\cite{wikner2023phantom,kocher19spectre,lipp18meltdown,guanciale:oakland16,nemati:microleakagetemplate,Kocher1996}.
Architectural constant-time reasoning~\cite{ct:Bernstein06,DBLP:conf/icisc/MolnarPSW05} accounts only for committed,
architecturally visible behavior, while many modern attacks exploit
\emph{target} (microarchitectural) behaviors outside that view:
Spectre-v1~\cite{kocher19spectre} via branch misspeculation,
Spectre-v4~\cite{horn18specv4} via store-to-load bypass,
Spectre-RSB~\cite{maisuradze18ret2spec,koruyeh18rsb} via return-stack poisoning,
Meltdown~\cite{lipp18meltdown} via out-of-order access to privileged memory,
and broader non-transient channels, i.e., a mechanism by which the
microarchitecture reveals information, e.g., a cache observer learning the
addresses touched,~\cite{mosier22lcm,vicarte21pandora}.
A useful formal framework should address leakage generically at the level where
the underlying microarchitectural contract is expressed.

Recent work proceeds attack by attack.
Shivakumar et al.~\cite{shivakumar23typing} give a value-dependent type system
for Spectre-v1 over an operational semantics with explicit misspeculation
machinery, and Arranz Olmos et al.~\cite{arranz25rsb} extend this to Spectre-RSB.
Tools such as Scam-V~\cite{scamv,scamv:buiras2021}, Spectector~\cite{guarnieri20spectector},
Pitchfork~\cite{cauligi20ctfoundations}, and
BinsecRel~\cite{daniel21haunted}
analyze speculative leakage via symbolic execution or relational reasoning,
while Blade~\cite{vassena21blade} and Serberus~\cite{mosier24serberus} provide
type-system and compiler-based mitigations.
These results are important, but share a structural limitation:
when the attack model changes, one typically revisits semantics, typing rules,
and soundness proof together, i.e., powerful for a single channel, but not generically applicable to others.

Axiomatic frameworks, e.g., leakage containment models
(LCMs)~\cite{mosier22lcm,cat-spectre}, offer a different decomposition.
Like axiomatic memory consistency models (MCMs), an LCM describes execution as
a graph of events and relations rather than a step-by-step machine.
Architectural communication is recorded by the reads-from relation
$\rf$ (which write supplies a read's value), coherence $\co$, and
from-reads $\fr$; syntactic dependencies by $\addr$, $\data$,
and $\ctrl$ (an event's value feeds another's address, data, or guard); and
target-side behavior by extra-architectural relations, chiefly $\tfo$
(transient fetch order, which places speculatively executed events) and
$\rfx$ (which write supplies a read's value \emph{microarchitecturally},
even when $\rf$ forbids it). Section~\ref{sec:background} defines
the relations precisely.
This is already the right level for describing \emph{where} target
executions may deviate from architectural ones and \emph{which} leakage
patterns are exposed to a given observer.
What remains missing is a reusable account of
\emph{what confidential quantity} a given graph pattern carries.

This paper develops that missing layer. We present an information-flow
type system formulated directly over axiomatic semantics (i.e., LCM-style
contracts). The axiomatic side supplies the legal graph family, the observer,
and the extra-architectural relations, while the type-theoretic side
classifies event values and derived observations by confidentiality, using
the same graph objects the contract already manipulates. When a new channel
is expressed by the axiomatic layer, the graph family changes but the typing
calculus does not. In addition, when a client proves (e.g., via
SLH~\cite{carruth:slh}) that a target observation collapses to a public
value, we refine types to avoid false positives without touching the typing
rules.

The discipline is \emph{value-flow} typing: confidentiality is
propagated along the relations through which values flow ($\rf$,
$\rfx$, $\data$), and the quantities an observer, i.e., the attacker, sees are typed from the
events that compute them. The labels are plain two-point lattice
elements that summarize confidentiality along these flows without
recording concrete runtime values. What value-flow
typing does provide in our approach is two different labels for the \emph{same} event according to its role: the value returned by a probe load may be typed
public while the effective address of that same load is typed secret
(Sec.~\ref{sec:overview}). A purely structural or taint-propagating
discipline cannot make this distinction.

Our central design decision is to separate \emph{event typing} from
\emph{observation typing}.
Event typing follows value-carrying edges ($\rf$, $\data$, $\rfx$) and assigns
each event a pair-valued confidentiality label $\ty{\ell_A}{\ell_T}$, where ${\ell_A}, {\ell_T}$ refer, resp., to architectural and microarchitectural types. Observation typing then lifts event types to the quantities an observer can distinguish: for a cache observer, a load's \emph{effective address} (joined
from $\addr$-predecessors' types) rather than its return value; for a
branch, the predicate (from $\data$-predecessors); and so on.
This mirrors the value/observation split of the classical noninterference
literature~\cite{volpano96,denning77}, lifted to axiomatic execution graphs.
To summarize we make the following contributions:
\begin{enumerate}[leftmargin=1.35em, itemsep=1pt]
  \item \textbf{A typing layer over axiomatic leakage contracts.}
    The novelty here is not in the typing rules, which are a deliberately
    small taint discipline, but in their composition with LCMs and in the
    two-layer design: pair-valued types $\ty{\ell_A}{\ell_T}$, and a split between the type of an event's value and the type of what an observer sees of it. Together these let one fixed calculus express leakage containment for every channel an LCM instance can describe.
  \item \textbf{Modular refinement interface.}
    A type-refinement operator to lower a target
    observation type on an external proof that the observation is safe,
    i.e., that its target-visible value cannot vary with secrets. By
    construction, refinement only removes flags, so it never causes a false
    positive (Proposition.~\ref{prop:mono}). The facts themselves are an explicit trust
    assumption (Definition~\ref{def:adequate}(iv)).
  \item \textbf{Conditional noninterference over execution graphs.}
    We prove soundness of containment under instance
    adequacy (Definition~\ref{def:adequate}). When all checked architectural
    labels are $\Low$, containment guarantees speculative constant-time
    (SCT)~\cite{cauligi20ctfoundations}: low-equivalent target executions
    are indistinguishable to the observer (Theorem~\ref{thm:cni}).
    Case studies in Sec.~\ref{sec:cases} and Appendix~\ref{app:other-channels} instantiate it by varying only the graph family.
  \item \textbf{Mechanized metatheory and implementation\footnote{The mechanization of the type system and its soundness in Isabelle/HOL and LLVM implementation are available at: \url{https://github.com/KTH-SAFE/clou-typesystem} 
  } .}
    We mechanize the type calculus and its soundness argument in
    Isabelle/HOL and implement the type system on top of the Clou LCM analysis tool~\cite{mosier22lcm}, reusing its C/LLVM front-end and alias analysis.
\end{enumerate}

\section{Overview}
\label{sec:overview}

This section walks through the framework on a single running example before the
formal development. The goal is to convey, in one picture, what the two typing
layers compute and why they are separated. All notation introduced informally
here is defined precisely in Sections~\ref{sec:background}--\ref{sec:security}.

\subsection{A Leak That Architectural Reasoning Misses}

Consider the canonical Spectre-v1 fragment:
\begin{lstlisting}[style=core, escapeinside={(*@}{@*)}]
if (idx < size_A) {      // bounds check
  x   = A[idx];          // event 5 or (*@5$_S$@*)
  tmp = B[x & 0xff];     // event 6 or (*@6$_S$@*)
}
\end{lstlisting}
Architecturally, the bounds check protects the array access: on any committed
execution, \texttt{idx} is in range and \texttt{A[idx]} is public. A
constant-time analysis that reasons only about committed executions therefore
sees no leak.

The hardware tells a different story. A processor may predict the branch taken,
speculatively execute the body with an out-of-bounds \texttt{idx}, and load a
\emph{secret} into \texttt{x}. The second line then uses that secret as an index
into \texttt{B}, and the cache line touched by \texttt{B[x \& 0xff]} reveals the
secret through timing. The leak lives entirely in the gap between what the ISA
permits and what the microarchitecture does.\looseness=-1

\subsection{Two Semantic Levels in One Graph}

Axiomatic leakage containment models (LCMs)~\cite{mosier22lcm} record both
levels in a single execution graph. Events are memory and branch operations;
edges are typed relations. Two families of edges matter here:
\begin{itemize}[leftmargin=1.25em, itemsep=1pt]
  \item \emph{Architectural} value flow: $\rf$ (reads-from) says which write a
    read observes in a committed execution.
  \item \emph{Target} value flow: $\rfx$ (extra-architectural reads-from) says
    which write a read may observe \emph{microarchitecturally}, even when no
    committed execution allows it.\looseness=-1
\end{itemize}
For our example, the transient load $5_S$ reads its value \emph{only}
microarchitecturally, from the secret source $w_{sec}$ via $\rfx$ and it has no
committed $\rf$ source, since $\rf$ relates committed events. Architecturally
$5_S$ does not read at all. Its architectural label comes from a public seed.
The whole point of an LCM is to make this target-only sourcing explicit at the
level of a graph, without an operational model of speculation.

\subsection{Layer 1: Event Typing (What Value Does an Event Carry?)}

We assign each event a \emph{pair} of confidentiality labels
$\ty{\ell_A}{\ell_T}$: $\ell_A$ is what the value looks like architecturally,
$\ell_T$ is what it looks like on the target (microarchitectural) semantics. The
lattice is the two-point $\{\Low,\High\}$.

$5_S$ has no committed $\rf$ source, so no rule raises $\ell_A$
above its seed, which defaults to public ($\Low$). Its only value source
is the $\rfx$ edge from the secret, which raises \emph{only} the target
component. Its type is thus $\LH$: architecturally it looks public,
microarchitecturally it carries a secret. This asymmetry, i.e., public in $\ell_A$ and
secret in $\ell_T$, is the type-level signature of speculative sourcing.

\subsection{Layer 2: Observation Typing }

An attacker does not read register values. It observes \emph{effects}, such as
which cache line a load touches. Observation typing asks, for each observable
effect, how sensitive it is.

Here is the subtle point that a single-layer system gets wrong. The probe $6_S =
\texttt{B[x \& 0xff]}$ reads from a \emph{public} table \texttt{B}, so
its returned value is typed from the public store it reads: its
event type is $\LL$. But its
\emph{effective address} depends on the secret \texttt{x} (the type of $5_S$,
which is $\LH$). The cache channel observes the address, not the
value. So the address observation is $\LH$ even
though the value observation is $\LL$\footnote{For $\texttt{B[i]}=\texttt{i}$, the secret-dependent result has event
type $\LL$ but address type $\LH$. Soundness relies on checked addresses
and guards (flow completeness, Definition~\ref{def:adequate}(iii));
Theorem~\ref{thm:cni} constrains checked observations, not every value's type.}.
\[
  \underbrace{\TypeEnv^*(6_S) = \LL}_{\text{value typed public}}
  \qquad
  \underbrace{\AddrTy(6_S) = \LH}_{\text{address leaks}}
\]
Separating the two layers is what lets the framework report
``the address is sensitive, while the tracked value-flow sources
are public''. Conflating the two layers either propagates address
sensitivity into the event type (losing this distinction) or misses
the address observation.
Our design choice is therefore to separate \emph{event typing}, which follows value-carrying edges, from \emph{observation typing}, which lifts event types to the quantities an observer can actually distinguish.

\subsection{Containment and Channel-Independence of the Calculus}

An observation is \emph{stable} when its two components agree:
$\LL$ and $\HH$ are stable. \emph{Containment} excludes target-only
secret sensitivity ($\LH$) at checked observations while permitting
sensitivity already classified architecturally ($\HH$). Our probe violates
it, so the analysis flags the leak.

The type rules mention only $\rf$, $\rfx$, $\data$, $\addr$, and
$\ctrl$, never a specific attack. A different attack (store-to-load bypass,
return-stack poisoning) changes \emph{which graph} the LCM produces, but not the
rules that type it: the same four event and seven observation rules handle all
five case studies of Sec.~\ref{sec:cases}, and only the graph family and
observer interface differ. When a defense such as Speculative Load Hardening
proves a target observation actually public, a \emph{refinement} step lowers its
type without touching any rule (Sec.~\ref{sec:refinement}).

\section{Background}
\label{sec:background}

\subsection{Axiomatic Execution Semantics}

Our starting point is the axiomatic style of semantics for memory consistency
models~\cite{alglave14herdingcats}.
Rather than describing how machine states evolve step by step, an axiomatic
semantics characterizes a \emph{set of legal execution graphs}: one first
considers candidate executions, i.e., graphs of events and relations such as program
order $\po$ and reads-from $\rf$, and retains exactly those satisfying the
model's \emph{consistency} axioms.
A candidate architectural graph contains:
\begin{itemize}[leftmargin=1.25em, itemsep=1pt]
  \item a finite set $E$ of events, including reads and writes;
  \item per-thread program order $\po \subseteq E \times E$;
  \item architectural communication relations $\rf$, $\co$, and $\fr$;
  \item syntactic dependency relations $\addr$, $\data$, and $\ctrl$.
\end{itemize}

Here an \emph{event} is a node representing one memory or branch operation on a
particular control-flow path, carrying its kind (read, write, or branch), the location it accesses, and the value it produces. The relations have their
standard meaning~\cite{alglave14herdingcats}.
If $(w,r)\in\rf$, read $r$ takes its value from write $w$.
The \emph{coherence order} $\co$ is a per-location total order on writes to the
same address, and \emph{from-reads} $\fr$ relates a read to every write that is
$\co$-after the write it read from. %
Together $\rf$, $\co$, and $\fr$ record all architectural communication through memory.
If $(e,m)\in\addr$, the value of $e$ contributes to the effective address of
memory event $m$.
If $(e,b)\in\data$, the value of $e$ contributes to the data written by a store
or to the predicate of branch $b$.
If $(b,u)\in\ctrl$, the execution of $u$ is guarded by branch $b$.
Our type system operates directly on these graphs, the same objects the
axiomatic contract already manipulates, so no auxiliary operational
misspeculation state is required.

\subsection{From MCMs to Leakage Containment Models}

LCMs~\cite{mosier22lcm} extend the architectural graph with target-side
relations that abstract how a microarchitecture may leak information.
A concrete graph has the form
\[
  \Graph = (E,\po,\rf,\co,\fr,\addr,\data,\ctrl,\tfo,\rfx,\cox,\frx).
\]
Our type system reads only
$(E,\rf,\rfx,\addr,\data,\ctrl)$. The remaining relations matter for
defining which graphs are legal.

The relation $\tfo$ (\emph{transient fetch order}) is a per-thread total order
on all fetched instructions. Instructions ordered by $\tfo$ but not $\po$ are
\emph{transient}.
The relations $\rfx$, $\cox$, $\frx$ mirror $\rf$, $\co$, $\fr$, but record
communication via \emph{extra-architectural state} (xstate) which are 
microarchitectural structures such as cache lines and load-store queue entries
that mediate information flow below the ISA.
Among these, $\rfx$ is the canonical value-carrying relation: $(w,r)\in\rfx$
means the target semantics allows read $r$ to obtain its value from $w$ even
though $(w,r)\notin\rf$.

\paragraph{Leakage detection.}
A \emph{leakage} occurs when the actual $\rfx$/$\cox$/$\frx$ placement deviates
from what $\rf$/$\co$/$\fr$ implies.
Concretely, the LCM enforces three non-interference predicates---rf-, co-, and
fr-non-interference---whose violation indicates that an interfering
microarchitectural actor has perturbed the expected xstate access pattern,
observable to an attacker via, e.g., cache-timing probes.

\paragraph{The transmitter taxonomy.}
The LCM classifies leakage-contributing instructions as \emph{transmitters}.
\begin{itemize}[leftmargin=1.25em, itemsep=1pt]
  \item An \emph{address transmitter} $t$ is any instruction whose xstate
    access is observable (it sources in a culprit $\rfx$ edge toward an
    observer $\bot$) and exposes a function of its effective address.
  \item A \emph{data transmitter} is an address transmitter $t$ whose
    address depends on a read $a$ (the \emph{access instruction}): the leaked
    address is a function of $a$'s return value.\looseness=-1
  \item A \emph{universal data transmitter (UDT)} is a data transmitter whose
    access instruction $a$ is further indexed by an attacker-controlled
    address, enabling arbitrary memory leakage.
  \item Control-flow variants mirror the above with $\ctrl$ instead of $\addr$.
\end{itemize}
We use this taxonomy later in Sec.~\ref{sec:cases} as the observer interface for our case studies.

Fix a program $P$, an LCM $\LCM$, and an observer $O$.
We write $\Exec{\LCM}{O}{P}$ for the set of candidate execution graphs in which
(i) the architectural projection satisfies the chosen MCM,
(ii) the target-side relations ($\rfx$, $\cox$, $\frx$) are consistent with
what $\LCM$ declares admissible (including deviations from $\rf$/$\co$/$\fr$ that constitute leakage),  
and (iii) the graph contains the exported witnesses for $O$
(Sec.~\ref{sec:observer-exports}).
Different observers may yield different graph families or exported
witnesses, even for the same program; the security statement
(Sec.~\ref{sec:security}) is thus relative to a fixed observer
$O$, and a claim for several observers conjoins the per-observer claims.

\subsection{Observers and Exported Witnesses}
\label{sec:observer-exports}

We fix the vocabulary used throughout. An \emph{observer} $O$ is the
attacker model: the relation on executions specifying which pairs $O$ can
distinguish (a cache observer distinguishes executions that touch different
cache lines). An \emph{observation} is a named aspect of a graph that the
calculus can type, such as a memory event's address or a branch predicate
(see the grammar in Sec.~\ref{sec:observations}).
An \emph{exported witness} $\chi$ is a graph pattern that the LCM instance
exports as evidence of an effect visible to $O$; the transmitter taxonomy
below is the main source of such witnesses. The \emph{observer interface}
of $O$ has two components: a function $\view_O$ mapping each
exported witness to the primitive observation it exposes
(Sec.~\ref{sec:observations}), and the set $\ObsSet_O(\Graph)$ of
observations checked on graph $\Graph$, called the
\emph{checked observations}. Every observation of $\Graph$ has a type;
containment constrains only the checked ones (Sec.~\ref{sec:security}).

The LCM transmitter taxonomy exports three families of witnesses. In each,
$r$ names the \emph{receiver}: the observer event (written $\bot$ in the
figures) that distinguishes the transmitter's effect via an $\rfx$ edge.
\begin{itemize}[leftmargin=1.25em, itemsep=1pt]
  \item $\AddrTx(t,r)$: receiver $r$ can distinguish the address effect of
    transmitter $t$ (formally, $(t,r)\in\rfx$);
  \item $\DataTx(a,t,r)$: additionally $(a,t)\in\addr$, so the value produced by access $a$ determines transmitter $t$'s address and is thereby leaked to receiver $r$;
  \item $\CtrlTx(b,t,r)$: additionally $(b,t)\in\ctrl$, so branch $b$ controls
    whether transmitter $t$ (observed by $r$) executes.
\end{itemize}

The typing discipline below is formulated generically: an exported witness
is any graph pattern mapped by $\view_O$ to one of the primitive
observations typed by the framework. The transmitter taxonomy is therefore
one concrete instantiation of the observer interface.

\section{Core Language and Event Graphs}
\label{sec:language}

The front-end of our framework converts source programs into the
event vocabulary.
Our core language is minimal. A program is a finite map from a totally ordered
set of labels $L$ to instructions; the order fixes the fall-through successor of
each non-jump instruction, and control instructions name their targets
explicitly, statically for $\mathsf{if}$ and direct $\mathsf{goto}$, via a
computed operand for indirect $\mathsf{goto}$. Loops are summarized by bounded
unrolling and calls are inlined~\cite{mosier22lcm}; returns are retained as
indirect jumps ($\mathsf{goto}\;\mathit{exp}$).
Analyzed programs, hence their graphs, are thus finite and
loop-free, the property the decidability arguments of
Secs.~\ref{sec:refinement} and~\ref{sec:impl} rely on.

Each instruction, when reached on a control-flow path, may emit a graph
\emph{event}: a \emph{read event} for a load, a \emph{write event} for a store,
and a \emph{branch event} for a conditional. %
Events are appended in traversal order, yielding program
order $\po$.
Register assignments emit no event, only update the
provenance maps below. This is the sense in which ``memory and branch
instructions become events, but not register assignments.''
\paragraph{Expressions.}
$
  \mathit{exp} \;::= c \;\mid x \;\mid \mathit{op}(\mathit{exp}_1,\ldots,\mathit{exp}_n) \;\mid
  \mathsf{load}(\mathit{exp}_{\mathit{addr}})
$

\paragraph{Instructions.}
$\begin{array}[t]{@{}r@{\;}c@{\;}l@{}}
  i &::=& x := \mathit{exp} \;\;\;\;
    \mid \mathsf{store}(\mathit{exp}_{\mathit{addr}},\, \mathit{exp}_{\mathit{val}}) \;\;\;\;
    \mid \mathsf{goto}\; L \;\;\;\;
    \mid \mathsf{goto}\; \mathit{exp} \\
    &\mid& \mathsf{if}\; \mathit{exp}\; \mathsf{then}\; L_1\; \mathsf{else}\; L_2
\end{array}$

\begin{remark}[Branch events]
Reifying branch instructions as first-class events extends the standard MCM
convention~\cite{alglave14herdingcats}, in which branches are implicit in the
$\ctrl$ relation rather than explicit nodes.
The extension is conservative. Branch events carry no $\rf$, $\co$, or $\fr$
edges, so projecting the graph to memory events recovers the standard MCM
structure exactly.
Observation typing requires it. Specifically, rule \textsc{Pred} types the
predicate of a named branch node $b$, and the $\CtrlTx$ export names branches
explicitly (Sec.~\ref{sec:observations}).
\end{remark}

\subsection{Graph Construction by Register Provenance}
\label{sec:graph-construction}

The graph builder traverses the compiled program and maintains two dataflow
maps at each program point:
\begin{itemize}[leftmargin=1.25em, itemsep=1pt]
  \item $\RegSrc(x) \subseteq E$: events whose values may flow into $x$.
  \item $\CtrlCtx \subseteq \BrEvt$: branch events guarding subsequent
    events on the current control-flow path.
\end{itemize}

Define the source-event function induced by $\RegSrc$ as:
\[
\begin{array}{@{}c@{}}
  \src(c) = \varnothing, \qquad \src(x) = \RegSrc(x), \\[2pt]
  \src(\mathit{op}(\mathit{exp}_1,\ldots,\mathit{exp}_n))
    = \src(\mathit{exp}_1) \cup \cdots \cup \src(\mathit{exp}_n).
\end{array}
\]

Intuitively, $\src(\mathit{exp})$ is the set of earlier events whose values can
influence expression $\mathit{exp}$. Since sources are sets, an
event may receive multiple $\addr$ or $\data$ edges.

\begin{table}[t]
\caption{Front-end graph construction. For a set $S \subseteq E$ and an event
$e$, $S \xrightarrow{R} e$ means $(s,e) \in R$ for every $s \in S$.
$\RegSrc$ is unchanged unless an update is shown. The $\ctrl$ edge records
that $e$ is guarded by all branches currently in scope.}
\label{tab:builder}
\centering\footnotesize
\setlength{\tabcolsep}{5pt}
\renewcommand{\arraystretch}{1.08}
\begin{tabularx}{\linewidth}{@{}>{\RaggedRight\arraybackslash}p{.35\linewidth}>{\RaggedRight\arraybackslash}X@{}}
\toprule
\textbf{Instruction} & \textbf{Graph construction} \\
\midrule
$x := c$
  & $\RegSrc(x) := \varnothing$; no event. \\[3pt]
$x := \mathit{op}(\mathit{exp}_1,\ldots,\mathit{exp}_n)$
  & $\RegSrc(x) := \bigcup_{i=1}^{n}\src(\mathit{exp}_i)$; no event. \\
\midrule
$x := \mathsf{load}(\mathit{exp}_a)$
  & Read event $e$; $\RegSrc(x) := \{e\}$.\newline
    $\src(\mathit{exp}_a)\xrightarrow{\addr}e$, $\CtrlCtx\xrightarrow{\ctrl}e$. \\[3pt]
$\mathsf{store}(\mathit{exp}_a,\mathit{exp}_v)$
  & Write event $e$;\newline
    $\src(\mathit{exp}_a)\xrightarrow{\addr}e$, $\src(\mathit{exp}_v)\xrightarrow{\data}e$, $\CtrlCtx\xrightarrow{\ctrl}e$. \\
\midrule
$\mathsf{if}\;\mathit{exp}\;\mathsf{then}\;L_1\;\mathsf{else}\;L_2$
  & Branch event $b$; $\src(\mathit{exp})\xrightarrow{\data}b$.\newline
    Analyse each successor under \mbox{$\CtrlCtx\cup\{b\}$}. \\[3pt]
$\mathsf{goto}\;\mathit{exp}$
  & Branch event $b$; $\src(\mathit{exp})\xrightarrow{\data}b$.\newline
    Analyse each admissible target label under \mbox{$\CtrlCtx\cup\{b\}$}. \\
\bottomrule
\end{tabularx}
\end{table}

Table~\ref{tab:builder} summarizes the emitted relations.
Register assignments never become graph nodes. Their
effect is to update $\RegSrc$, consulted when an event is created, which
keeps the graph consistent with MCM-style reasoning.
At join points, $\RegSrc$ and $\CtrlCtx$ maps are merged by set union, making
the construction a standard monotone dataflow computation that terminates on
finite programs.

\begin{remark}[Multi-source joins]
If $\RegSrc(x) = \{e_1, e_2, \cdots\}$ and a load uses $x$ as its address, all
$(e_1, e_\ell) \in \addr$, $(e_2, e_\ell) \in \addr$, etc., are emitted.
Rules in Sec.~\ref{sec:observations} (e.g., D-Addr) join the types of all $e_i$ over-approximating
all possible flows.
\end{remark}

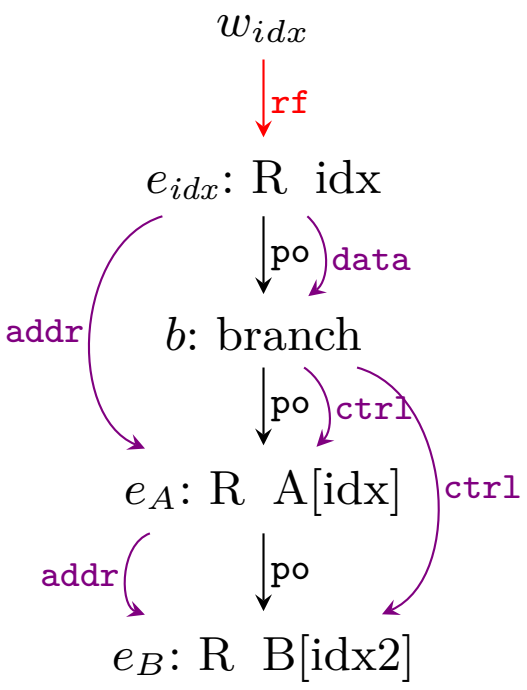
\begin{figure}[t]
\centering
\begin{minipage}[t]{0.26\linewidth}
\vspace{0pt}
\begin{lstlisting}[style=core, frame=single, showlines=true, escapeinside={(*@}{@*)}]
(*@\color{teal}\bfseries// Source@*)
if (idx < sizeA) {
  tmp1  = idx * 4;
  addrA = baseA + tmp1;
  v     = *addrA;
  tmp2  = v ^ mask;
  idx2  = tmp2 & 0xff;
  addrB = baseB + idx2;
  leak  = *addrB;
}

\end{lstlisting}
\end{minipage}%
\hspace{6.4pt}%
\begin{minipage}[t]{0.38\linewidth}
\vspace{0pt}
\begin{lstlisting}[style=core, frame=single, escapeinside={(*@}{@*)}]
(*@\color{teal}\bfseries// Core language compilation@*)
L0: x_i  := load(a_idx)  //e_idx
L1: x_c  := x_i < sizeA
L2: if x_c then L3 else L10
L3: x_t1 := x_i * 4
L4: x_aA := baseA + x_t1
L5: x_v  := load(x_aA)  //e_A
L6: x_t2 := x_v ^ mask
L7: x_i2 := x_t2 & 0xff
L8: x_aB := baseB + x_i2
L9: x_lk := load(x_aB)  //e_B
L10: ...
\end{lstlisting}
\end{minipage}\hfill
\begin{minipage}[t]{0.28\linewidth}
\vspace{0pt}
\centering
\begin{tikzpicture}[->,>=stealth,shorten >=1pt,auto,font=\footnotesize,
    node/.style={rectangle,draw=none,fill=none,minimum size=1mm}]
    \node[node, align=center] (widx) {$w_{idx}$};
    \node[node, align=center] (idx) [below=.55cm of widx]
        {$e_{\mathit{idx}}$: R\;\;{idx}};
    \node[node, align=center] (br) [below=.55cm of idx]
        {$b$: branch};
    \node[node, align=center] (ea) [below=.55cm of br]
        {$e_A$: R\;\;A[idx]};
    \node[node, align=center] (eb) [below=.55cm of ea]
        {$e_B$: R\;\;B[idx2]};

    \path[every node/.style={font=\sffamily\scriptsize, fill=none, inner sep=1.2pt}]
        (widx) edge [red] node[right] {$\rf$} (idx)
        (idx) edge node[right] {$\po$}    (br)
        (idx) edge[violet, bend left=50] node[right] {$\data$}    (br)
        (br)  edge node[right] {$\po$}    (ea)
        (br)  edge [violet, bend left=50] node[right] {$\ctrl$}    (ea)
        (ea)  edge node[right] {$\po$}           (eb)
        (br)  edge [violet, bend left=70]
              node[right] {$\ctrl$}              (eb)
        (idx) edge [violet, bend right=70]
              node[left]  {$\addr$}              (ea)
        (ea)  edge [violet, bend right=70]
              node[left]  {$\addr$}              (eb)
        ;
\end{tikzpicture}
\end{minipage}
\caption{A Spectre-v1-shaped code compiled to the core language and its event~graph.\looseness=-1}
\label{fig:graphbuilder}
\end{figure}
Fig.~\ref{fig:graphbuilder} illustrates graph construction on a
Spectre-v1-shaped snippet.
Registers never appear as graph nodes but their influence is summarized by direct
$\data$, $\addr$, and $\ctrl$ edges.
The graph builder produces the committed event graph by traversing
all control-flow paths and merging $\RegSrc$ maps at join points via
set union. The LCM instance then extends this graph with transient
events and target-only relations such as $\tfo$ and $\rfx$.
Merging at join points may over-approximate dependencies and raise
computed types. This is conservative for dependency propagation;
soundness of containment judgments additionally requires instance
adequacy (Definition~\ref{def:adequate}).

\section{A Type System over LCM Execution Graphs}
\label{sec:typing}

For typing, first, \emph{event typing} infers the confidentiality of event values under the architectural and target semantics, then \emph{observation typing} derives types for what an observer can distinguish. Capturing value flow once at the event layer keeps the framework generic, as different observers and channel models only change the observations exported from the graph.

\subsection{Security Lattice, Event Payloads, and Seed Labels}

We use the two-element lattice $\{\Low,\High\}$ with $\Low \sqsubseteq \High$.
An \emph{event type} is a pair $\ty{\ell_A}{\ell_T}\in\{\Low,\High\}^2$ with
$\ell_A\sqsubseteq\ell_T$: the first component records architectural
confidentiality, the second records target confidentiality.
The three relevant elements are $\LL$ (public/stable), $\LH$
(architecturally public, target-secret), and $\HH$ (secret/stable).
We write $\stable(\tau)$ iff both components coincide. The stable/transient distinction is borrowed from Blade~\cite{vassena21blade}.

Throughout the type system, $e$, $m$, $w$, and $b$ range over graph
\emph{events}: $e$ is a generic event, $m$ a memory
event, $w$ a write, and $b$ a branch. Every event produces exactly one
semantic datum, its \emph{payload}: a read's return value, a
write's stored datum, or a branch's predicate. We write $\ValObs(e)$ for the
observation of that payload.\looseness=-1

After register elimination, not every contributor to a payload or address is
represented by a predecessor event.
Constants, fixed base symbols, and policy-labelled memory regions are typical
\emph{residuals}: source atoms that survive def-use elimination without becoming
events. Write $\mathsf{Res}_\mathsf{val}(e)$ for the set of residual atoms
contributing to the payload of event $e$, and $\mathsf{Res}_\mathsf{addr}(m)$
for those contributing to the effective address of memory event $m$. A fixed
\emph{policy labelling} $\lambda_{\mathit{pol}} : \mathsf{Atom}\to\Ty$ assigns
each residual atom its declared confidentiality (e.g., a public base pointer is
$\LL$ and a secret region is $\HH$).

The front-end then provides pair-valued \emph{seed labels}
$\BaseVal(e)$ and $\BaseAddr(m)$ in $\Ty$ as the join of the policy labels of
the relevant \mbox{residuals}:\looseness=-1
\begin{align*}
  \BaseVal(e) = \bigsqcup_{a\in\mathsf{Res}_\mathsf{val}(e)}\lambda_{\mathit{pol}}(a),\;\;\
  \BaseAddr(m) = \bigsqcup_{a\in\mathsf{Res}_\mathsf{addr}(m)}\lambda_{\mathit{pol}}(a),
\end{align*}
with the empty join equal to $\LL$.
Seeds are pair-valued because architectural and target projections may expose
different information.
For a target-only (transient) event $e$ with no committed architectural
counterpart, $\pA{\BaseVal(e)}=\Low$ while
$\pT{\BaseVal(e)}$ reflects the policy label on the target path.
The Spectre-RSB case study (Sec.~\ref{sec:rsb-case}) illustrates this: gadget load
$g_1$ reads a secret unreachable architecturally, giving
$\BaseVal(g_1)=\LH$. This is consistent with the seed over-approximation
requirement (Definition~\ref{def:adequate}(ii)), which applies per component
and per semantics. The target component
$\pT{\BaseVal(g_1)}=\High$ over-approximates the target view, where the
load reads a secret; the architectural component $\pA{\BaseVal(g_1)}=\Low$
over-approximates the architectural view, where the load does not execute
and its payload is vacuously constant. Seeding $\HH$ would also be sound
but would hide the leak (Sec.~\ref{sec:rsb-case}).

Stores and branch predicates do not need $\BaseVal$ seed labels.
After register elimination, a store's data argument and a branch's predicate
trace to predecessor events via $\data$ edges, and their only residual
contributors are literal constants, public by definition (the empty join
defaults to $\LL$). Effective addresses, of stores as much as of
loads, routinely involve residual base pointers and region symbols,
seeded by $\BaseAddr$. This is why, among the derived forms of
Sec.~\ref{sec:observations}, only \textsc{(D-Addr)} carries a base term.

\subsection{Event Typing Rules}
\label{sec:event-rules}

We write $\Graph \vdash_{\SemA} e : \ell$ and $\Graph \vdash_{\SemT} e : \ell$
for the architectural and target typing judgments.
A derivable label $\ell$ is a lower bound on the \emph{computed type}. The
least environment $\TypeEnv^*_\Graph$
joins
derivable labels componentwise, $\pi_x(\Gamma_{\mathcal G}^{*}(e)) = \bigsqcup\{\ell \mid \mathcal G \vdash_x e : \ell\}$ for $x \in \{A, T\}$. It is the tightest environment closed under the rules. Its
semantic reading is \emph{conditional}, i.e.,
relative to the graph's fixed communication structure (its $\rf$/$\rfx$
placement and guard outcomes), every secret contribution to $e$'s
payload--from a policy-labelled residual (via \textsc{Base}) or from an event
source (via \textsc{RF}, \textsc{Data}, \textsc{T-RFX})--makes $\High$
derivable, so $\TypeEnv^*_\Graph(e)$ \emph{upper-bounds} the payload's
sensitivity along value-flow paths. The converse never holds, i.e., a $\High$-typed
payload may in fact be public (sound conservatism). Two forms of influence are
deliberately \emph{not} folded into event types: sensitivity of \emph{which
cell} a read returns (mediated by its effective address) and of \emph{whether}
an event executes (mediated by control). Folding them in would conflate value
with address leakage. Instead, both surface as address and control observations, 
and end-to-end soundness is recovered by
requiring those observations to be checked (\emph{flow completeness},
condition~(iii) of Definition~\ref{def:adequate}).

\begin{figure}[t]
\centering\small
\[
\begin{array}{@{}c@{\qquad}c@{}}
\infer[\textsc{Base}]
      {\Graph \vdash_{\SemX} e : \ell}
      {\pi_x(\BaseVal(e)) = \ell}
&
\infer[\textsc{RF}]
      {\Graph \vdash_{\SemX} r : \ell}
      {(w,r) \in \rf \quad \Graph \vdash_{\SemX} w : \ell}
\\[3ex]
\infer[\textsc{Data}]
      {\Graph \vdash_{\SemX} e' : \ell}
      {(e,e') \in \data \quad \Graph \vdash_{\SemX} e : \ell}
&
\infer[\textsc{T-RFX}]
      {\Graph \vdash_{\SemT} r : \ell}
      {(w,r) \in \rfx \quad \Graph \vdash_{\SemT} w : \ell}
\end{array}
\]
\caption{Event typing rules.
\textsc{Base}, \textsc{RF}, and \textsc{Data} apply to
architectural ($x{=}A$) and target ($x{=}T$) judgments, using the
corresponding seed components in \textsc{Base}.
\textsc{T-RFX} is target-specific: $\rfx$ is a
microarch. read source invisible to committed execution.
This asymmetry enables $\ell_A\neq\ell_T$ in the pair type.}
\label{fig:event-rules}

\end{figure}

In Fig.~\ref{fig:event-rules}, \textsc{Base}, \textsc{RF}, and
\textsc{Data} are shared by both judgments, although \textsc{Base} uses
the corresponding seed component, which may differ between views.
Rule \textsc{T-RFX} is the sole target-specific rule because $\rfx$ records a
microarchitectural source invisible to the committed execution.

Unequal components can arise from asymmetric seeds or
\textsc{T-RFX}; \textsc{RF} and \textsc{Data} propagate labels separately
in each view, including target-side $\High$ labels derived by
\textsc{T-RFX}, yielding $\LH$ at successors whose architectural
component remains $\Low$.
Concretely, in the Spectre-v1 example, the transient
read $5_S$ has no committed $\rf$ source, so its architectural component stays
at the seed default $\pi_A(\BaseVal(5_S))=\Low$, while $w_{sec}\xrightarrow{\rfx}5_S$
lets \textsc{T-RFX} raise $\ell_T$ to $\High$.
Hence $\TypeEnv^*(5_S)=\LH$.

The least event typing is:
$
  \TypeEnv^*_\Graph(e) \;\triangleq\;
  \ty{
    \bigsqcup \{\ell \mid \Graph \vdash_{\SemA} e : \ell\}
  }{
    \bigsqcup \{\ell \mid \Graph \vdash_{\SemT} e : \ell\}
  }.
$

\begin{lemma}[Least event typing]
\label{lem:least}
For every finite graph $\Graph$ and well-formed base labels
(i.e., $\pA{\BaseVal(e)} \sqsubseteq \pT{\BaseVal(e)}$ for all $e$),
the event rules have a unique least environment $\TypeEnv^*_\Graph$ with
$\pA{\TypeEnv^*_\Graph(e)} \sqsubseteq \pT{\TypeEnv^*_\Graph(e)}$
for all $e$.
\end{lemma}

\begin{proof}[Sketch]
Monotone Horn inferences over $\{\Low,\High\}^{|E|}$ have a unique least
fixed point by Knaster--Tarski~\cite{tarski1955lattice}.
For the componentwise invariant: if $\Graph\vdash_A e:\High$, by
induction on the derivation, $\Graph\vdash_T e:\High$ holds as well
(rules \textsc{RF} and \textsc{Data} are shared; for \textsc{Base},
the well-formedness hypothesis gives
$\pA{\BaseVal(e)}\sqsubseteq\pT{\BaseVal(e)}$,
so $\pA{\BaseVal(e)}=\High$ implies $\pT{\BaseVal(e)}=\High$).
Hence $\ell_A \sqsubseteq \ell_T$ at the least fixed point.
\end{proof}

\subsection{Observation Typing}
\label{sec:observations}

Event types classify the confidentiality of \emph{values produced} by events.
Security checks are performed on \emph{observations}, i.e., the quantities an
observer can actually distinguish, such as effective addresses, stored data,
branch predicates, and exported witnesses.
Each observation names the event and the aspect being observed:\looseness=-1

\begin{itemize}[leftmargin=1.25em, itemsep=1pt]
  \item The value returned by event $e$, $\ValObs(e)$
  \item The address used by memory event $m$, $\AddrObs(m)$
  \item The data written by store event $w$, $\StoreObs(w)$
  \item The branch predicate evaluated by branch $b$, $\PredObs(b)$
  \item The control context in which event $u$ executes, $\CtrlObs(u)$
  \item An exported witness $\chi$ (Sec.~\ref{sec:observer-exports}), $\TxObs(\chi)$.
\end{itemize}
$\StoreObs$ serves value-revealing channels such as silent-store
suppression and data-dependent prefetching~\cite{vicarte21pandora}. The
cache observer never checks it.

\begin{figure}[t]
\[
\infer[\textsc{Val}]
      {\Graph \vdash \ValObs(e) : \TypeEnv^*_\Graph(e)}
      {}
\qquad
\infer[\textsc{Addr-Base}]
      {\Graph \vdash \AddrObs(m) : \BaseAddr(m)}
      {}
\]
\[
\infer[\textsc{Addr}]
      {\Graph \vdash \AddrObs(m) : \TypeEnv^*_\Graph(e)}
      {(e,m) \in \addr}
\qquad
\infer[\textsc{Store}]
      {\Graph \vdash \StoreObs(w) : \TypeEnv^*_\Graph(e)}
      {(e,w) \in \data}
\]
\[
\infer[\textsc{Pred}]
      {\Graph \vdash \PredObs(b) : \TypeEnv^*_\Graph(e)}
      {(e,b) \in \data}
\]
\[
\infer[\textsc{Ctrl}]
      {\Graph \vdash \CtrlObs(u) : \tau}
      {(b,u) \in \ctrl \quad \Graph \vdash \PredObs(b) : \tau}
\qquad
\infer[\textsc{Export}]
      {\Graph \vdash \TxObs(\chi) : \tau}
      {\view_O(\chi)=o \quad \Graph \vdash o : \tau}
\]
\caption{Observation typing rules.
Each rule derives a lower bound $\tau$ on the final observation type
$\ObsTy_\Graph(o)=\bigsqcup\{\tau\mid\Graph\vdash o:\tau\}$, the join over
\emph{all} applicable rule instances; multiple
$\addr$-, $\data$-, or $\ctrl$-predecessors are thereby handled correctly (see derived
forms (D-Addr)--(D-Ctrl)).
Rule \textsc{Addr-Base} seeds the address type from residual non-event atoms
(e.g., a policy-labeled base pointer); no analogous rule is needed for stores
or branch predicates, whose residuals are public constants.
Rule \textsc{Ctrl} chains predicate types through control dependences.
Rule \textsc{Export} maps exported witnesses to primitive observations via
$\view_O$.  %
}
\label{fig:obs-rules}
\end{figure}

We write $\Graph \vdash o : \tau$ for the judgment that observation $o$ has
lower-bound type $\tau$.
As Fig.~\ref{fig:obs-rules} indicates, the rules use $\TypeEnv^*_\Graph(e)$ as the event type source.
The final type of observation $o$ is $\ObsTy_\Graph(o)\triangleq
\bigsqcup\{\tau\mid\Graph\vdash o:\tau\}$.
When the relevant predecessor set is empty, the join defaults to $\LL$.

Using $\AddrTy(m)$ as shorthand for $\ObsTy(\AddrObs(m))$ (and similarly for
other rules), the derived forms based on the rules in Fig.~\ref{fig:obs-rules}  are:
\begin{alignat}{2}
  \AddrTy(m) &= \BaseAddr(m) \join
       \smashoperator{\bigjoin_{(e,m)\in\addr}} \TypeEnv^*_\Graph(e)
       &\quad& \text{(\textsc{D-Addr})}\\[2pt]
  \DataTy(w) &= \smashoperator{\bigjoin_{(e,w)\in\data}} \TypeEnv^*_\Graph(e)
       && \text{(\textsc{D-Data})}\\[2pt]
  \PredTy(b) &= \smashoperator{\bigjoin_{(e,b)\in\data}} \TypeEnv^*_\Graph(e)
       && \text{(\textsc{D-Pred})}\\[2pt]
  \CtrlTy(u) &= \smashoperator{\bigjoin_{(b,u)\in\ctrl}} \PredTy(b)
       && \text{(\textsc{D-Ctrl})}
\end{alignat}

The separation between the two layers is a modularity choice. The event
layer defines once how sensitivity propagates along value-flow edges, and the
observation layer uses those event types to classify what an observer sees.
For a fixed graph and seeds, changing which observations are checked leaves
the event types unchanged.
An example is the Spectre-v1 probe $6_S$ we discussed in Sec.~\ref{sec:overview},
where its tracked value-flow sources are public while the address
is secret, i.e., $\TypeEnv^*_{\Graph}(6_S)=\LL$ yet
$\AddrTy(6_S)=\LH$.
The selected value may still depend on the secret index.
This typing distinction is only possible because $\addr$ and
$\ctrl$ are handled in the observation layer, not the event layer.
They describe how a value becomes observable,
while direct value flow is tracked at the event layer.
Merging the two layers would force $\TypeEnv^*(6_S)=\LH$,
conflating value-flow sensitivity with address sensitivity. The split
is not a precision device. Rules that also propagate address and guard
sensitivity into event values type every address and guard observation $\LL$
exactly when ours do (mechanized,
Appendix~\ref{app:mechanization}).

Rule \textsc{Export} in Fig.~\ref{fig:obs-rules} is intentionally generic.
The observer interface supplies the mapping $\view_O$ from exported
witnesses to primitive observations:
\[
\begin{array}{@{}c@{}}
  \view_O(\AddrTx(t,r)) = \AddrObs(t), \qquad
  \view_O(\DataTx(a,t,r)) = \ValObs(a), \\[2pt]
  \view_O(\CtrlTx(b,t,r)) = \PredObs(b).
\end{array}
\]
The transmitter taxonomy is thus one concrete client of the observation layer.

\subsection{Refinement of Observation Types}
\label{sec:refinement}

The least typing $\TypeEnv^*_\Graph$ is conservative and sometimes leads to typing an
observation $\LH$ (flagged as a potential leak) even when an external argument
shows it is actually safe. Refinement is a hook for supplying such an argument
and lowering the type, without weakening the guarantee.

An observation $o$ is \emph{safe} if an attacker cannot distinguish it, i.e., its
target-visible value is the same in any two runs that agree on public inputs.
A \emph{refinement fact} is a proof of this property for one observation,
established outside the type system (e.g., by a \emph{static analysis} or a
\emph{compiler pass}). We write $\Facts_\Graph$ for the set of facts supplied for
graph $\Graph$. Given a fact for $o$, the operator $\Refine$ lowers the
target component of that observation to its architectural component, which
preserves the pair-type invariant $\ell_A\sqsubseteq\ell_T$:

\[
  \Refine_{\Facts_\Graph}(o,\tau) =
  \begin{cases}
    \ty{\pA{\tau}}{\pA{\tau}} & \text{if $\Facts_\Graph$ proves $o$ safe},\\
    \tau & \text{otherwise.}
  \end{cases}
\]
Refinement applies at the observation layer: the event rules, the
observation rules, and the derived forms (D-Addr)--(D-Ctrl) are all unchanged,
and the type the analysis checks for observation $o$ is
$\ObsTy^{\Facts_\Graph}_\Graph(o) \triangleq
\Refine_{\Facts_\Graph}\bigl(o,\ObsTy_\Graph(o)\bigr)$. With no facts,
$\ObsTy^{\Facts_\Graph}_\Graph=\ObsTy_\Graph$. 

The design makes the trust boundary explicit. Because $\Refine$ only
ever \emph{lowers} a component, a fact can remove a flag ($\LH$ to $\LL$) but
never introduce one, so refinement never causes a false positive
(Proposition~\ref{prop:mono}). What an \emph{incorrect} fact can do is hide a
leak, by accepting a genuinely leaky $\LH$ observation. Facts are therefore
part of the trusted base, and Theorem~\ref{thm:cni} states their validity as
adequacy condition~(iv).

\begin{table}[t]
\caption{Refinement fact families. \checkmark: discharged
automatically. $\circ$: structured support in the audited fact channel.
Unmarked: assertable via the allowlist only.}
\label{tab:refine}
\centering\footnotesize
\setlength{\tabcolsep}{4pt}
\renewcommand{\arraystretch}{1.2}
\begin{tabularx}{\linewidth}{@{}>{\RaggedRight\arraybackslash}p{0.22\linewidth}>{\RaggedRight\arraybackslash}p{0.28\linewidth}>{\RaggedRight\arraybackslash}X@{}}
\toprule
\textbf{Family} & \textbf{Certifies} & \textbf{Instances}\\
\midrule
Address \mbox{confinement} & the observed address is public & index masking via
known-bits (\checkmark), points-to region analysis\\
Path closure & the flagged transient path is unrealizable & SLH marker
($\circ$), fence, bounds check dominating all $\tfo$ paths, retpoline\\
Source pruning & every $\rf/\rfx$ source of the value is public & SSBD
(store bypass disabled), public-table load via self-composition and SMT\\
Imported verdicts & safety is proved outside the tool & analyst allowlist
($\circ$), external verifiers such as Binsec/Rel~\cite{daniel21haunted}\\
\bottomrule
\end{tabularx}%

\end{table}

Whether an observation is safe is decidable on the finite, loop-free
graph the front-end produces.
Table~\ref{tab:refine} organizes facts by the over-approximation each
one discharges: the observed address, the reachable transient paths, or the
possible sources of a value. \emph{Imported verdicts} carry such arguments
when produced outside the tool. Any argument establishing an observation
safe counts as a fact (adequacy condition~(iv) asks no more). The marks record how an instance enters the
trusted base: a \checkmark{} fact adds nothing to it, while a $\circ$ fact
is sound exactly when its audit is.
One distinction in the table matters for soundness. Index masking is a
compile-time fact: known-bits analysis can verify that the effective address is
confined to a \emph{single cache line} (merely bounding the index to a public
range is not enough, since the access may still touch a secret-dependent
line). Confinement fixes the observed line, not the address. The offset
can still select the value read, so the fact is sound only with a seed on that
value, $\LH$ for a transient read. SLH's mask, by contrast, is a runtime predicate invisible to compile-time
analysis, so we accept the compiler's hardening marker as a contract fact on
$\tfo$-gated paths instead of re-proving it.

\section{Security Criterion and Metatheory}
\label{sec:security}

Fix an observer $O$ with interface $(\view_O,\ObsSet_O)$, where $\ObsSet_O(\Graph)$ denotes the
checked observations on graph $\Graph$.
A common strengthening in the spirit of architectural constant-time requires
all architecturally visible addresses and predicates to be public
($\pA{\AddrTy(m)}=\Low$ and $\pA{\PredTy(b)}=\Low$ for all $m,b$), ruling
out leaks already present at the architectural level.
The core containment condition is more general and requires that \emph{the target semantics must not introduce leaks beyond the architectural semantics for any checked observation~\cite{guanciale20inspectre}. }

\subsection{Containment as Stability}

An observation $o$ is \emph{stable} in graph $\Graph$ if its type has equal
components:
\[
\stable(\ObsTy_\Graph(o)) \iff \pA{\ObsTy_\Graph(o)} = \pT{\ObsTy_\Graph(o)}.
\]
Both $\LL$ and $\HH$ are stable. The former is public everywhere, the latter secret in both views, so (\emph{conservatively speaking}) the architecture already leaks, and the target does not increase the information flow sensitivity.
Containment permits an observation to be classified as public or secret in both views. The unstable type
$\LH$ identifies target-only sensitivity and violates containment.
Containment requires that no checked observation is $\LH$ on any legal graph:
\[
  P \models^{\mathrm{contain}}_{\LCM,O}
  \;\iff\;
  \forall \Graph \in \Exec{\LCM}{O}{P}.\;
  \forall o \in \ObsSet_O(\Graph).\;
  \stable(\ObsTy^{\Facts_\Graph}_\Graph(o)).
\]
(For a set of observers, containment is the conjunction over its
members.)

\paragraph{Semantic objects.}
A \emph{hardware execution} $\rho$ of $P$ is a run of $P$ on the modeled
microarchitecture: a sequence of committed and transient operations, each
with its payload, effective address, or predicate, together with the final
microarchitectural state. Initial states are \emph{low-equivalent} if they
agree on all $\Low$ inputs. We compare runs from such states under the
same adversarial directives (predictions and speculation depths), calling
them \emph{low-equivalent executions}. The observer $O$
\emph{distinguishes} two executions if its relation separates them;
for the cache observer, if they touch different cache lines or differ
in whether a guarded access runs (Sec.~\ref{sec:cache-observer}).
We use an observer-relative formulation of \emph{speculative
constant-time} (SCT)~\cite{cauligi20ctfoundations}: $P$ satisfies SCT
for $O$ if $O$ distinguishes no two low-equivalent hardware executions
of $P$.

\paragraph{Relation to SNI and SCT.}
Classic noninterference~\cite{goguen82interference,volpano96} requires
runs from low-equivalent initial states to produce identical $\Low$
outputs. Speculative noninterference
(SNI)~\cite{guarnieri20spectector} instead requires low-equivalent
executions that are indistinguishable \emph{architecturally} to remain
indistinguishable under speculation: speculation must add no leakage
beyond what the program already leaks. Together with sequential
constant-time for the same observer, SNI yields
SCT~\cite{cauligi20ctfoundations}.
Containment expresses this architectural baseline through a static
sensitivity policy: $\LL$ and $\HH$ are permitted, while $\LH$ violates
containment. Hence the calculus keeps two labels rather than typing
the target view alone. This separates target-only sensitivity from
sensitivity already classified architecturally.
The refinement operator (Sec.~\ref{sec:refinement}) and seeding
discipline of Sec.~\ref{sec:cases} also rely on this separation.
For $\HH$, the policy permits target sensitivity without comparing
which or how much secret information the two views disclose; this
differs from run-level SNI. Theorem~\ref{thm:cni}(b) recovers SCT for
$O$ under adequacy and containment when every checked architectural
component is $\Low$.

Theorem~\ref{thm:cni} relies on four adequacy conditions. Their justification
can reuse model and observer proofs but must cover the program's graphs,
seeds, and refinement facts.

\begin{definition}[Contained execution]
\label{def:contained}
A hardware execution $\rho$ of $P$ is \emph{contained} in
$\Graph\in\Exec{\LCM}{O}{P}$ if
(1) every operation of $\rho$ is represented by an event of $\Graph$;
(2) every value communication of $\rho$ (a read obtaining its value from a
write, architecturally or by speculative forwarding, or an operation
consuming another's result as an operand) is covered by an $\rf$, $\data$,
or $\rfx$ edge of $\Graph$; and
(3) the effective address of every memory event and the predicate of every
branch of $\rho$ are functions only of the payloads of its $\addr$-
(resp.\ $\data$-) predecessors in $\Graph$ and of its residual atoms.
\end{definition}

\begin{definition}[Adequate instance]
\label{def:adequate}
The triple $(\LCM,O,\Facts)$ is \emph{adequate} for $P$ if
(i)~\emph{[graph coverage]} every two low-equivalent hardware executions
of $P$ are contained in a common $\Graph \in \Exec{\LCM}{O}{P}$ and read from
the same writes until an address or a guard differs;
(ii)~\emph{[seed soundness]} $\BaseVal(e)$ and $\BaseAddr(m)$ component-wise
over-approximate the sensitivity that \emph{residual} (non-event) sources
contribute to each event $e$'s payload and memory event $m$'s address;
(iii)~\emph{[observer completeness]} $\ObsSet_O(\Graph)$ contains every
observation by which $O$ distinguishes executions contained in $\Graph$,
and, in addition, $\AddrObs(m)$ and $\CtrlObs(m)$ for every memory event $m$
(\emph{flow completeness}); and
(iv)~\emph{[fact soundness]} every refinement fact in $\Facts_\Graph$ holds
on the executions contained in $\Graph$.
\end{definition}

\begin{theorem}[Soundness]
\label{thm:cni}
Let $(\LCM,O,\Facts)$ be adequate for $P$ and suppose
$P\models^{\mathrm{contain}}_{\LCM,O}$. Then:
(a)~if $O$ distinguishes two low-equivalent hardware executions contained in
$\Graph$, then some checked observation $o$ of $\Graph$ that differs between
them has architectural component $\High$, that is,
$\pA{\ObsTy^{\Facts_\Graph}_\Graph(o)}=\High$; and
(b)~if all checked observations of all legal graphs have architectural
component $\Low$, then $P$ satisfies speculative constant-time for $O$.
\end{theorem}

\begin{proof}[Sketch]
Order observations lexicographically by fetch order and then by aspect
rank within an event (guard\! $\prec$\! address\! $\prec$\! payload). This order is
well-founded. 
Take two low-equivalent executions $O$ distinguishes, contained in a common legal
graph by (i), and the earliest checked observation $o$ that differs between
them, which exists by (iii). Either its sources differed or the
machine itself behaved differently: the read took its value from another write, or the
event ran in only one execution. The second is impossible for the earliest
$o$. Another write means an address or a guard already differed (i), and a skipped event
means its guard did. Both resolve before $o$ and are checked by (iii). Hence $o$ differs by value flow, from a $\High$
residual (ii) or a secret source along $\rf/\data/\rfx$ (i), and the event
rules give $o$ target type $\High$. Refinement cannot mask it, as
certified observations do not diverge (iv). Containment then forces $o$'s
architectural component to $\High$, giving (a).
Part (b) is the
contrapositive of (a): with all checked architectural components $\Low$, no
checked observation differs between low-equivalent executions, and (iii)
leaves $O$ no unchecked way to distinguish them, which is SCT.
\end{proof}

Intuitively, (a) says microarchitectural leaks cannot hide behind an
architecturally clean typing. If the target distinguishes
low-equivalent inputs, the analysis will flag an architecturally
sensitive observation; (b) is the constant-time~consequence.\looseness=-1

The four adequacy conditions localize modeling obligations: (i) and (iii)
are properties of the LCM and its observer interface, and for the cache
observer we \emph{prove} (iii) (Sec.~\ref{sec:cache-observer},
Proposition~\ref{prop:cache-complete}); (ii) is discharged by the policy
labelling at instantiation; (iv) per refinement fact. The flow-completeness half of (iii) covers a deliberate blind spot.
Event types ignore an access's address and whether it runs
(Sec.~\ref{sec:event-rules}), so such sensitivity is flagged at
$\AddrObs$ or $\CtrlObs$, exactly the observations it keeps in the checked
set.

\paragraph{Monotonicity under refinement.}
A useful design property is that improving the contract or supplying stronger
facts refines the analysis result without changing the calculus.

\begin{proposition}[Monotonicity]
\label{prop:mono}
Fix $P$, $\LCM$, and $O$.
Suppose the analysis inputs change only by
(i) removing infeasible target-side relations (e.g., $\rfx$) from the legal graphs, or
(ii) adding sound refinement facts to $\Facts_\Graph$ for some $\Graph$.
Then, for every legal graph of the refined analysis, every event type
$\TypeEnv^*_\Graph(e)$ and every refined observation type $\ObsTy^{\Facts_\Graph}_\Graph(o)$ is
component-wise $\sqsubseteq$ its value before refinement.
\end{proposition}

\begin{proof}[Proof sketch]
For (i), removing $\rfx$ edges removes Horn-clause premises of the form
$(w,r)\in\rfx$, and fewer derivable facts decrease the least fixed point
component-wise, so observation types decrease as their monotone images.
With facts fixed, $\Refine$ is also monotone in its type argument.
For (ii), if $\Facts_\Graph\subseteq\Facts'_\Graph$, then for every
observation $o$,
$\ObsTy^{\Facts'_\Graph}_\Graph(o)\sqsubseteq
\ObsTy^{\Facts_\Graph}_\Graph(o)$:
added facts can only lower the target component to the architectural one.
Event types are unchanged.
\end{proof}

The framework is thus \emph{conservative by design}: a containment
certificate remains valid when the contract is strengthened or new facts are
discovered; only the analysis inputs change, never the rules.

\subsection{Discharging Observer Completeness: The Cache Observer}
\label{sec:cache-observer}

Condition~(iii) of Definition~\ref{def:adequate} carries the modeling burden of the
observer interface and must be established per observer: every observation
distinguishable by $O$ must be checked, and $\ObsSet_O(\Graph)$ must
contain the address and control observations of every memory event.
We discharge it here for the cache observer
$O_{\mathit{cache}}$ used in all our case studies.

\paragraph{The cache observer.}
$O_{\mathit{cache}}$ is the standard access-granularity cache
adversary~\cite{mosier22lcm}: writing $\mathsf{line}(m)$ for the cache line
of memory event $m$, two executions agreeing on low inputs are
distinguishable iff they differ on $\mathsf{line}(m)$ for some executed $m$,
or on whether some branch-guarded $m$ executes; returned values and sub-line
address bits are invisible.

\paragraph{Exported witnesses.}
For $O_{\mathit{cache}}$ the observation set is
\[
\begin{aligned}
  \ObsSet_{O_{\mathit{cache}}}(\Graph) =\;
  &\{\,\AddrObs(m) \mid m \in \MemEvt(\Graph)\,\}\\
  \cup\;&\{\,\CtrlObs(m) \mid m \in \MemEvt(\Graph)\,\},
\end{aligned}
\]
i.e., the address and control context of every memory event. The transmitter
exports of Sec.~\ref{sec:observer-exports} map into this set: $\AddrTx(t,\bot)$
yields $\AddrObs(t)$, and $\CtrlTx(b,t,\bot)$ yields $\CtrlObs(t)$ (via
$\PredObs(b)$).

\begin{proposition}[Cache-observer completeness]
\label{prop:cache-complete}
$O_{\mathit{cache}}$ satisfies condition~(iii) of
Definition~\ref{def:adequate}: (1) every difference detectable by
$O_{\mathit{cache}}$ between two low-equivalent executions contained in
$\Graph$ is a difference in an aspect named by some
$o\in\ObsSet_{O_{\mathit{cache}}}(\Graph)$, and (2) flow completeness
holds.
\end{proposition}

\begin{proof}
Two low-equivalent executions are
$O_{\mathit{cache}}$-distinguishable if they differ in
$\mathsf{line}(m)$ for some executed memory event $m$, or in whether some
guarded memory event $m$ executes. By $\mathsf{line}$'s definition, the
former is a difference in the effective address of $m$, the aspect named by
$\AddrObs(m)$. The latter is itself the aspect named by $\CtrlObs(m)$,
with no appeal to guards (tying execution to guards is the typing step of
Theorem~\ref{thm:cni}, licensed by the equal-directives convention). Both
lie in
$\ObsSet_{O_{\mathit{cache}}}(\Graph)$, which contains
$\AddrObs(m)$ and $\CtrlObs(m)$ for \emph{every} memory event of
$\Graph$, the same fact that gives (2) directly.
\end{proof}

For the cache observer, then, (iii) is not an assumption but a consequence of
how the transmitter taxonomy is built. The proposition is deliberately
\emph{structural}---membership in $\ObsSet$ only; the complementary typing
claim, that the checked observation witnessing the first divergence receives
target type $\High$, lives in the proof of Theorem~\ref{thm:cni}, where flow
completeness licenses the minimality step. An observer that also reads
values would enlarge $\ObsSet$ with $\ValObs$ witnesses and re-establish an
analogous statement; the two-layer design localizes that change to the
observer interface.

\subsection{Mechanization and Trusted Base}
\label{sec:mechanization}
\label{sec:tcb}

We mechanize the typing and refinement calculus in Isabelle/HOL,
proving leastness, pair-type invariants, monotonicity, and
soundness. The proof orders aspects within events and connects
execution records to cache observations and traces. Under explicit
coverage and adequacy assumptions, containment and architectural
$\Low$ labels for all checked observations guarantee speculative
constant-time for the formalized cache observer.
Graph and seed generation, model adequacy, refinement-fact discharge,
and the LLVM pass remain trusted.
Appendix~\ref{app:mechanization} details the formalized results
and trusted components.

\section{Case Studies}
\suppressfloats[t]
\label{sec:cases}

The case studies use the same front-end, event-typing, and observation-typing rules.
What changes from one case to the next is the axiomatic execution graph family and the observer exports.
For convenience, when $\chi$ is an exported transmitter instance, we write
$
  \LeakTy(\chi) \;\triangleq\; \ObsTy_\Graph(\TxObs(\chi)).
$

\begin{figure}[t]
\centering
\resizebox{0.7\linewidth}{!}{%
\begin{tikzpicture}[->,>=stealth,shorten >=1pt,auto,node distance=.38cm,
    node/.style={rectangle,draw=none,fill=none,minimum size=1mm}]
    \footnotesize

    \node[node, align=center] (wpub) {$w_{pub}$: public source\\($\Gamma^*=\LL$)};
    \node[node, align=center] (wsec) [right=1.5cm of wpub] {$w_{sec}$: secret source\\($\Gamma^*=\HH$)};
    \node[node, align=center] (ry) [below=.45cm of $(wpub)!0.5!(wsec)$] {2: R\,$y \rightarrow {x_y}$\\ ($\Gamma^*=\LL$)};
    \node[node, align=center] (br) [below=.32cm of ry] {$b$: branch \\($\PredTy(b)=\LL$)};
    \node[node, align=center] (ra) [below left=.42cm and .7cm of br] {5: R\,$A+{x_y} \rightarrow {x_4}$\\ ($\Gamma^*=\LL$)};
    \node[node, align=center] (raS) [below right=.42cm and .7cm of br] {$5_S$: R$_S\,\,A+{x_y} \rightarrow {x_4}$\\ ($\Gamma^*=\LH$)};
    \node[node, align=center] (rb) [below=.32cm of ra] {6: R\,\,$B+{(x_4 \& \mathtt{0xff})} \rightarrow {x_5}$\\ ($\Gamma^*=\LL$)};
    \node[node, align=center] (rbS) [below=.32cm of raS] {$6_S$: R$_S\,B+{(x_4 \& \mathtt{0xff})} \rightarrow {x_5}$\\ ($\Gamma^*=\LL$)};
    \node[node, align=center, draw=black, inner sep=2pt] (obs1)
    [below=.6cm of $(rb)!0.5!(rbS)$]
    {$\AddrTy(6_S)=\LH$;\; $\chi=\AddrTx(6_S,\bot)$; $\LeakTy(\chi)=\LH$};

    \path[every node/.style={font=\sffamily\tiny, fill=none, inner sep=1pt}]
        (wpub) edge [red, bend right=10] node[left] {$\rf$} (ry)
        (ry) edge [violet, right, bend left=10] node {$\data$} (br)
        (ry) edge [left, bend right=10] node {$\po,\tfo$} (br)
        (br) edge [left, bend right=5] node {$\po,\tfo$} (ra)
        (br) edge [violet, right, bend left=5] node {$\ctrl$} (ra)
        (br) edge [left, bend right=5] node {$\tfo$} (raS)
        (br) edge [violet, right, bend left=5] node {$\ctrl$} (raS)
        (br) edge [violet, bend left=0] node[right] {$\ctrl$} (rb)
        (br) edge [violet, bend right=0] node[left] {$\ctrl$} (rbS)
        (ry) edge [violet, bend right=10] node[left] {$\addr$} (ra)
        (ry) edge [violet, bend left=10] node[right] {$\addr$} (raS)
        (ra) edge [violet, bend left=10] node[right] {$\addr$} (rb)
        (ra) edge [bend right=10] node[left] {$\po,\tfo$} (rb)
        (raS) edge [violet, bend left=10] node[right] {$\addr$} (rbS)
        (raS) edge [bend right=10] node[left] {$\tfo$} (rbS)
        (wpub) edge [red] node[left] {$\rf$} (ra)
        (wsec) edge [orange,near end] node[right] {$\rfx$} (raS)
        ;
\end{tikzpicture}%
}
\caption{Spectre-v1.  The secret enters through $\rfx(w_{sec},5_S)$, which
raises $\Gamma^*(5_S)$ to $\LH$.  Rule (D-Addr) then lifts that type to the probe address even though $\Gamma^*(6_S)$ itself remains $\LL$.}
\label{fig:v1}
\label{fig:spectre-graphs}
\end{figure}
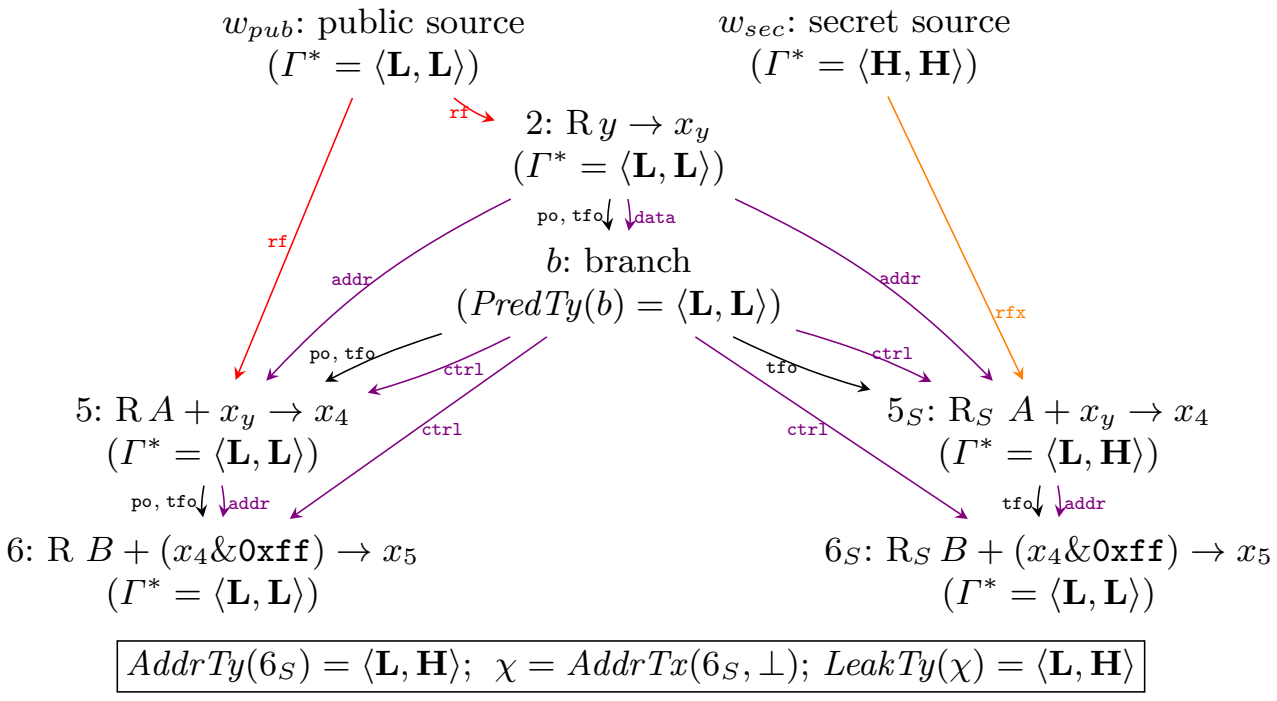

\Needspace{13\baselineskip}
\subsection{Case Study 1: Spectre-v1}
\label{sec:specv1}
Consider the standard branch-misprediction pattern.

\begin{wrapfigure}{r}{0.54\linewidth}
\begin{lstlisting}[style=core, escapeinside={(*@}{@*)}]
(*@\color{teal}\bfseries// Source@*)
if (idx < sizeA) {
  x   = A[idx];       // event 5/(*@5$_S$@*)
  tmp = B[x & 0xff];  // event 6/(*@6$_S$@*)
}
(*@\color{teal}\bfseries// Core language (committed path)@*)
x_y  := load(addr_y)       // event 2
x_c  := x_y < sizeA
b:   if x_c then L_in else L_end
L_in:
x_4  := load(baseA + x_y)  // event 5/(*@5$_S$@*)
x_5  := load(baseB + (x_4 & 0xff))// event 6/(*@6$_S$@*)
\end{lstlisting}

\vspace{-\baselineskip}%
\end{wrapfigure}
The LCM adds transient copies $5_S$, $6_S$ under $\tfo$ from $b$, with the
same $\addr$ predecessors, and permits $5_S$ to read from the secret write
$w_{sec}$ via $\rfx$.
Fig.~\ref{fig:v1} shows a graph
$\Graph_{v1} \in \Exec{\LCM_{v1}}{O_{\mathit{cache}}}{P}$.
Note that the execution graphs in our case studies are simplified (xstate
components are not presented and some edges are missing) for readability.

\paragraph{Derivation.}
The transient read $5_S$ has no $\rf$ source, so no rule raises its
architectural component above the seed $\pi_A(\BaseVal(5_S))=\Low$. 
Its sole target source is the secret write via
$\rfx(w_{sec},5_S)$, so \textsc{T-RFX} gives $\ell_{T}=\High$, and
$\TypeEnv^*(5_S)=\LH$. The probe event $6_S$ is crucial.
Its public value-flow sources (array $B$, with no $\rfx$) give
$\TypeEnv^*_{\Graph_{v1}}(6_S) = \LL$.
What becomes unstable is its \emph{effective address}:
\[
  \AddrTy(6_S)\!=\!\BaseAddr(6_S)\join\TypeEnv^*_{\Graph_{v1}}(5_S)\!=\!
  \LL\!\join\!\LH\!=\!\LH.
\]
Using the LCM transmitter interface,
$\view_{O_{\mathit{cache}}}(\AddrTx(6_S,\bot)) =\AddrObs(6_S)$,
so $\ObsTy_{\Graph_{v1}}(\TxObs(\AddrTx(6_S,\bot)))=\LH$ and containment fails.
The analysis correctly separates \emph{event value} from \emph{address
observation}: the probe has value type $\LL$ and address type $\LH$.

\begin{figure}[b]
\centering
\resizebox{0.9\linewidth}{!}{%
\begin{tikzpicture}[->,>=stealth,shorten >=1pt,auto,node distance=.38cm,
    node/.style={rectangle,draw=none,fill=none,minimum size=1mm}]
    \footnotesize

    \node[node, align=center] (wpub) {$w_{pub}$: public source\\($\Gamma^*=\LL$)};
    \node[node, align=center] (wsec) [right=1.5cm of wpub] {$w_{sec}$: secret source\\($\Gamma^*=\HH$)};
    \node[node, align=center] (ry) [below=.45cm of $(wpub)!0.5!(wsec)$] {2: R\,$y \rightarrow {x_y}$\\($\Gamma^*=\LL$)};
    \node[node, align=center] (br) [below=.32cm of ry] {$b$: branch\\($\PredTy(b)=\LL$)};
    \node[node, align=center] (raS) [below right=.42cm and .7cm of br] {$5_S$: R$_S\,A+{x_y} \rightarrow {x_4}$\\($\Gamma^*=\LH$)};
    \node[node, align=center] (rbS) [below=.32cm of raS] {$6_S$: R$_S\,B+({x_4} \mathbin{\&} \mathtt{0xff} \mathbin{\&} msf) \rightarrow {x_5}$\\($\Gamma^*=\LL$)};

    \node[node, align=left] (phi) [left=4mm of rbS]
        {$\phi_{slh}$: $\AddrObs(6_S)$ safe\\(masked index $=0$: one public line)};

    \coordinate (graphmid) at ($(phi.west)!0.5!(wsec.east)$);

    \node[node, align=center, draw=black, inner sep=2pt] (obs2)
       [below=.3cm of {graphmid |- rbS.south}]
      {$\AddrTy(6_S)=\LH$; {$\Refine_{\Facts_{\Graph_{v1}}}(\AddrObs(6_S),\LH)=\LL$}; %
      $\ObsTy^{\Facts_{\Graph_{v1}}}_{\Graph_{v1}}(\TxObs(\AddrTx(6_S,\bot)))=\LL$};

    \path[every node/.style={font=\sffamily\tiny, fill=none, inner sep=1pt}]
        (wpub) edge [red, bend right=10] node[left] {$\rf$} (ry)
        (ry) edge [violet, right, bend left=10] node {$\data$} (br)
        (ry) edge [left, bend right=10] node {$\po,\tfo$} (br)
        (ry) edge [violet, bend left=12] node[right] {$\addr$} (raS)
        (br) edge [right, bend left=5] node {$\tfo$} (raS)
        (br) edge [violet, left, bend right=5] node {$\ctrl$} (raS)
        (br) edge [violet, bend right=0] node[left] {$\ctrl$} (rbS)
        (raS) edge [violet, bend left=10] node[right] {$\addr$} (rbS)
        (raS) edge [bend right=10] node[left] {$\tfo$} (rbS)
        (wsec) edge [orange] node[right] {$\rfx$} (raS)
        (phi.east) edge [dashed] (rbS.west)
        ;
\end{tikzpicture}%
}
\caption{SLH refinement.  The event graph is unchanged. Masking affects
precision through an additional semantic fact, not through new event rules.}
\label{fig:slh}
\end{figure}
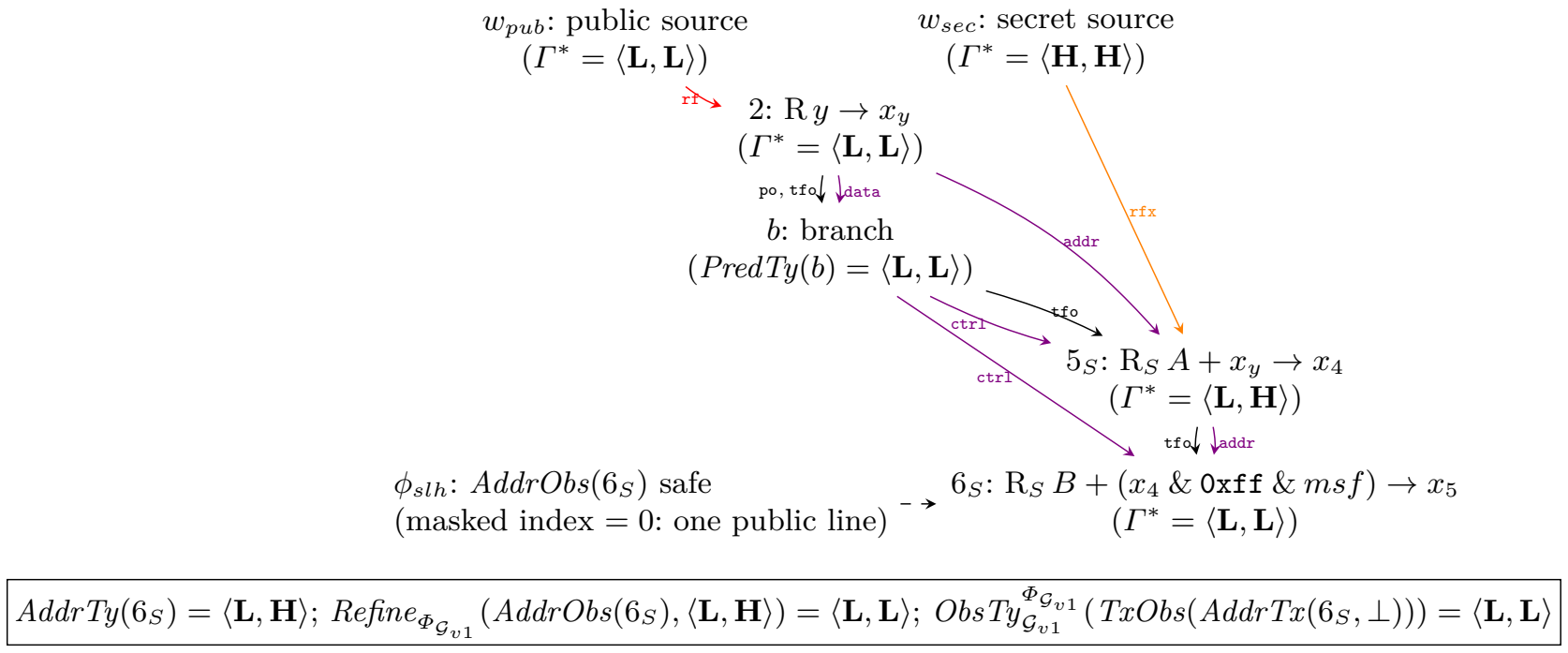

\subsection{Case Study 2: SLH as a Refinement Client}
Speculative Load Hardening (SLH)~\cite{carruth:slh} transforms the transient path:

\begin{wrapfigure}{r}{0.65\linewidth}
\begin{lstlisting}[style=core, escapeinside={(*@}{@*)}]
(*@\color{teal}\bfseries// Core language with SLH applied (transient path)@*)
x_y := load(addr_y)               // event 2
x_c := x_y < sizeA
b:  if x_c then L_in else L_end

(*@\color{teal}\bfseries// Transient path:@*)
L_in:
x_4 := load(baseA + x_y)         // (*@5$_S$@*)
msf := speculation_mask(b) // msf=0 on misprediction
x_5 := load(baseB + (x_4 & 0xff & msf)) // (*@6$_S$@*), masked index
\end{lstlisting}
\end{wrapfigure}
SLH masks the loaded value before use as an address (\texttt{msf\,=\,0}
on misspeculated paths).
In our framework, this does not change the \emph{event graph} and the graph builder
still records an $\addr$ dependence from $5_S$ to $6_S$, so $\AddrTy(6_S)$
is still computed as $\LH$ before refinement.
What changes is the availability of a sound refinement fact
$\phi_{slh}\in\Facts_{\Graph_{v1}}$, i.e., a proof that $\AddrObs(6_S)$ is safe. It
holds because on misspeculated paths the masked index is provably zero, so the
probe address is a single fixed (public) cache line and cannot vary with the
secret. The refinement interface therefore yields:
\[
  \Refine_{\Facts_{\Graph_{v1}}}(\AddrObs(6_S),\LH)=\LL,
\]
and hence
$\ObsTy^{\Facts_{\Graph_{v1}}}_{\Graph_{v1}}(\TxObs(\AddrTx(6_S,\bot)))=\LL$.
Containment is restored without changing the core typing rules.
This is exactly the role refinement is meant to play: precision improvements
arrive as better facts, not as a new type system.\looseness=-1

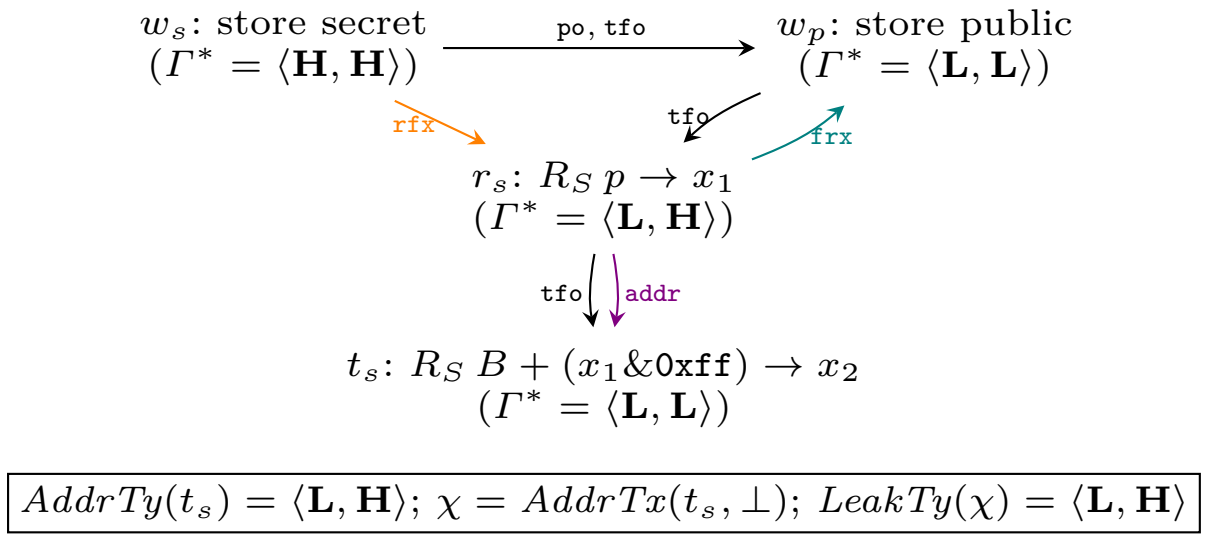
\begin{figure}[]
\centering
\begin{tikzpicture}[->,>=stealth,shorten >=1pt,auto,node distance=.45cm,
    node/.style={rectangle,draw=none,fill=none,minimum size=1mm}]
    \scriptsize
    \node[node, align=center] (ws) {$w_s$: store secret\\($\Gamma^*=\HH$)};
    \node[node, align=center] (wp) [right=2.1cm of ws] {$w_p$: store public\\($\Gamma^*=\LL$)};
    \node[node, align=center] (r) [below=.65cm of $(ws)!0.5!(wp)$] {$r_s$: $R_S$\,$p \rightarrow {x_1}$\\($\Gamma^*=\LH$)};
    \node[node, align=center] (t) [below=.52cm of r] {$t_s$: $R_S$\,$B+{(x_1 \& \mathtt{0xff})} \rightarrow {x_2}$\\($\Gamma^*=\LL$)};
    \node[node, align=center, draw=black, inner sep=2pt] (obs3) [below=.2cm of t]
        {$\AddrTy(t_s)=\LH$; $\chi=\AddrTx(t_s,\bot)$; $\LeakTy(\chi)=\LH$};
    \path[every node/.style={font=\sffamily\tiny, fill=none, inner sep=1.2pt}]
        (ws) edge [above] node {$\po,\tfo$} (wp)
        (wp) edge [bend right=10, left] node {$\tfo$} (r)
        (r) edge [teal, bend right=10, right] node {$\frx$} (wp)
        (r) edge [bend right=10, left] node {$\tfo$} (t)
        (ws) edge [orange, left] node {$\rfx$} (r)
        (r) edge [violet, bend left=10, right] node {$\addr$} (t)
        ;
\end{tikzpicture}%
\caption{Spectre-v4. The secret store $w_s$ is
overwritten by the public $w_p$. The load runs
speculatively as the transient $r_s$, forwarding the stale $w_s$
($\rfx$) instead of the committed $w_p$; $\frx(r_s,w_p)$ marks the bypass.
$r_s$ has no $\rf$, hence architecturally $\Low$ by default,
while \textsc{T-RFX} raises its target component to $\High$; the probe
address $t_s$ inherits $\LH$.}
\label{fig:v4}
\end{figure}

\subsection{Case Study 3: Spectre-v4 (Store-to-Load Bypass)}

\begin{wrapfigure}{r}{0.6\linewidth}
\vspace{-1em}%
\begin{lstlisting}[style=core, escapeinside={(*@}{@*)}]
(*@\color{teal}\bfseries// Source @*)
*ptr = secret;        // stale committed write (*@w$_s$@*)
*ptr = public;        // later committed write (*@$w_p$@*)
v    = *ptr;          // load (*@r$_s$@*)
tmp  = B[v & 0xff];   // probe (*@t$_s$@*)
(*@\color{teal}\bfseries// Core language @*)
w_s: store(ptr, x_secret)
w_p: store(ptr, x_public)
x_1 := load(ptr)        // transient load event (*@r$_s$@*)
x_2 := load(baseB+(x_1 & 0xff))  // transient probe (*@t$_s$@*)
\end{lstlisting}
\end{wrapfigure}
Store forwarding lets the load $r_s$ read from a stale same-address write ($w_s$) in speculation. In Fig.~\ref{fig:v4} this is denoted by edge
$\frx(r_s,w_p)$, which can be understood as reads-before, meaning that $r_s$ reads from an xstate element  before it is overwritten by $w_p$.
As in every case, the typing layer reads only the target-only edge $\rfx(w_s,r_s)$; $\frx$ records why that forward is stale but is not itself a typing input.

\paragraph{Derivation.}
$\pA{\TypeEnv^*_{\Graph_{v4}}(r_s)}=\Low$: $r_s$ (transient) has
neither $\rf$ nor $\data$, so only \textsc{Base} applies. With no residual
value sources its seed is the empty join, $\LL$.
But $\pT{\TypeEnv^*_{\Graph_{v4}}(r_s)}=\High$ as \textsc{T-RFX} fires on the
stale forward $\rfx(w_s,r_s)$, whose source $w_s$ is secret, so the join is
$\High$. Hence $\TypeEnv^*_{\Graph_{v4}}(r_s)=\LH$.
The probe $t_s$ has public value-flow sources, but its address depends on
$r_s$:
\[
  \AddrTy(t_s)\!=\!\BaseAddr(t_s)\join\TypeEnv^*_{\Graph_{v4}}(r_s)
             \!=\!\LL\join\LH\!=\!\LH.
\]
Via the export interface
$\ObsTy_{\Graph_{v4}}(\TxObs(\AddrTx(t_s,\bot)))\!=\!\LH$, so containment
fails. The leak needs no branch misprediction: the axiomatic layer hands the
typing layer the same target-only edge $\rfx$ as in the branch-speculation
cases, and the calculus treats it identically.

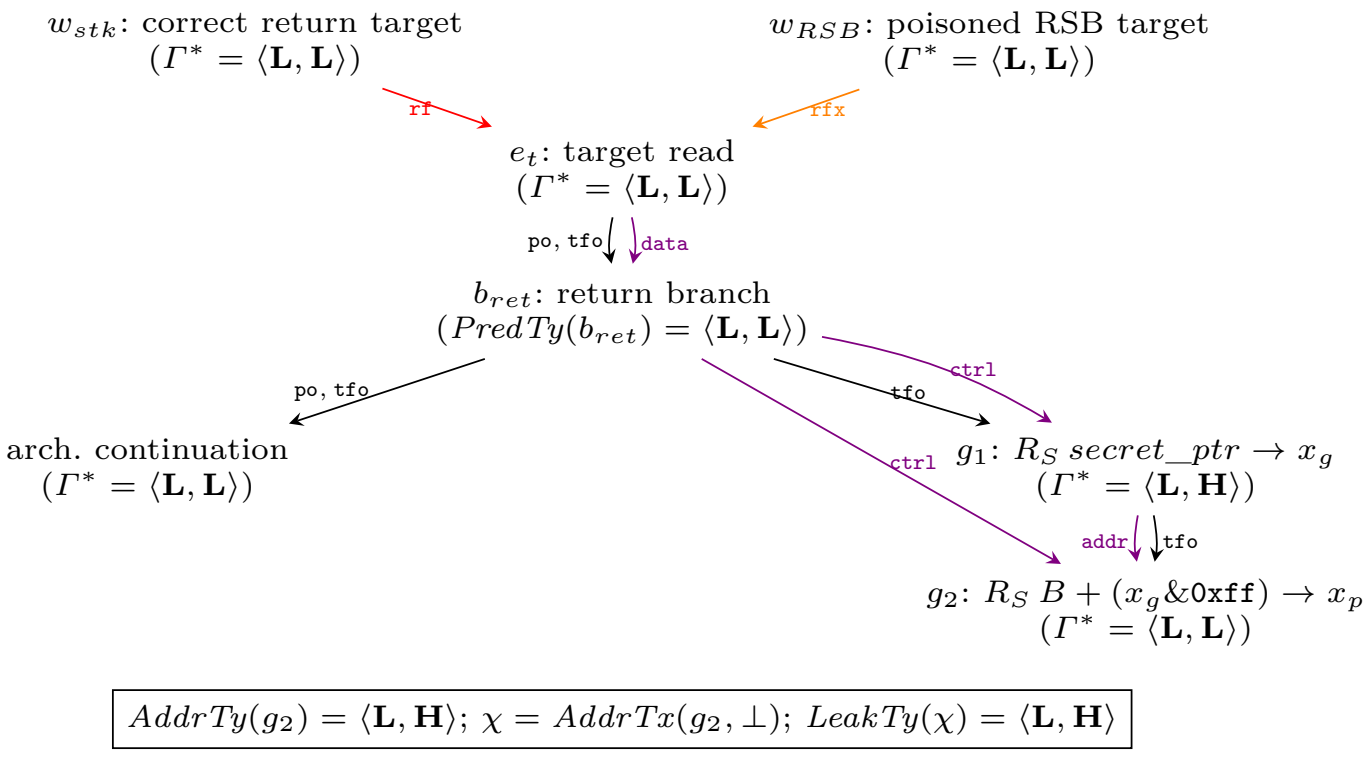
\begin{figure}[t]
\centering
\resizebox{0.75\linewidth}{!}{%
\begin{tikzpicture}[->,>=stealth,shorten >=1pt,auto,node distance=.45cm,
    node/.style={rectangle,draw=none,fill=none,minimum size=1mm}]
    \scriptsize
    \node[node, align=center] (wstk) {$w_{stk}$: correct return target\\($\Gamma^*=\LL$)};
    \node[node, align=center] (wrsb) [right=2.2cm of wstk] {$w_{RSB}$: poisoned RSB target\\($\Gamma^*=\LL$)};
    \node[node, align=center] (et) [below=.65cm of $(wstk)!0.5!(wrsb)$] {$e_t$: target read\\($\Gamma^*=\LL$)};
    \node[node, align=center] (bret) [below=.4cm of et] {$b_{ret}$: return branch\\($\PredTy(b_{ret})=\LL$)};
    \node[node, align=center] (cont) [below left=.52cm and .95cm of bret] {arch. continuation\\ ($\Gamma^*=\LL$)};
    \node[node, align=center] (g1) [below right=.52cm and .95cm of bret] {$g_1$: {$R_S$}\,$secret\_ptr \rightarrow {x_g}$ \\($\Gamma^*=\LH$)};
    \node[node, align=center] (g2) [below=.4cm of g1] {$g_2$: $R_S$\,$B+{(x_g \& \mathtt{0xff})} \rightarrow {x_p}$\\($\Gamma^*=\LL$)};
    \node[node, align=center, draw=black, inner sep=3pt] (obs4) [below=2.6cm of bret]
    {$\AddrTy(g_2)=\LH$; $\chi=\AddrTx(g_2,\bot)$; $\LeakTy(\chi)=\LH$};
    \path[every node/.style={font=\sffamily\tiny, fill=none, inner sep=1.2pt}]
        (wstk) edge [red, left] node {$\rf$} (et)
        (wrsb) edge [orange, right] node {$\rfx$} (et)
        (et) edge [violet,right, bend left=12] node {$\data$} (bret)
        (et) edge [left, bend right=12] node {$\po,\tfo$} (bret)
        (bret) edge [left] node {$\po,\tfo\;$} (cont)
        (bret) edge [right] node {$\tfo$} (g1)
        (g1) edge [bend left=10, right] node {$\tfo$} (g2)
        (g1) edge [violet, bend right=10, left] node {$\addr$} (g2)
        (bret) edge [violet, bend left=10] node[right] {$\ctrl$} (g1)
        (bret) edge [violet] node[right] {$\ctrl$} (g2)
        ;
\end{tikzpicture}%
}
\caption{Spectre-RSB.  The return target itself remains public, but the RSB
LCM family admits a target-only path to a gadget whose secret read is typed
$\LH$.  Return-table hardening removes the $\tfo$ path.}
\label{fig:rsb}
\end{figure}

\subsection{Case Study 4: Spectre-RSB}
\label{sec:rsb-case}

\begin{wrapfigure}{r}{0.65\linewidth}
\vspace{-0.75em}
\begin{lstlisting}[style=core, escapeinside={(*@}{@*)}]
(*@\color{teal}\bfseries// Source (victim) @*)
ret;             //return from function
// (attacker-planted transient gadget)
g1  = *secret_ptr;
tmp = B[g1 & 0xff];
(*@\color{teal}\bfseries// Core language @*)
x_t := load(stk) // event e_t: read return target
                 // rf((*@w$_{stk}$@*), e_t) [call stack]
                 // rfx((*@w$_{RSB}$@*),e_t) [poisoned entry]
b_ret: goto x_t  // return branch; data(e_t, b_ret)
// architectural continuation (committed):
<normal code after return>
// gadget (under tfo from b_ret misprediction):
x_g := load(secret_ptr)//g1: target-only; BaseVal(g1)=LH
x_p := load(baseB+(x_g & 0xff))//g2:target-only;addr(g1,g2)
\end{lstlisting}
\end{wrapfigure}
The return-target read $e_t$ has a public architectural source $w_{stk}$ and a
target source $w_{RSB}$, so
$\TypeEnv^*_{\Graph_{RSB}}(e_t)=\LL$ and the return predicate is low.
The leak comes not from the return target but from the RSB LCM family admitting
a transient path to a gadget absent from the architectural continuation.
This is where pair-valued base labels matter.
The secret gadget load $g_1$ has no matching architectural observation, but
reads secret data on the target path.
We assign $\BaseVal(g_1)=\LH$, which yields
$\TypeEnv^*_{\Graph_{RSB}}(g_1)=\LH$.

\paragraph{Derivation.} $g_1$ is target-only (absent from $\po$) and
$\pi_A(\BaseVal(g_1))=\Low$: architecturally the event does not exist, so its
architectural observation is vacuously constant and  $\Low$ typed. 
On the target path the event reads $\mathit{secret\_ptr}$ ($\HH$ by policy), so
$\pi_T(\BaseVal(g_1))=\High$ over-approximates as condition~(ii) of Definition~\ref{def:adequate} requires. Precision in the architectural component is
what makes the attack visible: seeding $\HH$ instead would also
over-approximate sensitivity, but the resulting observation types would be
stable and containment would silently accept a genuinely leaky gadget.

Rule (D-Addr) then gives
$\AddrTy(g_2)=\LH$ and 
$\ObsTy_{\Graph_{RSB}}(\TxObs(\AddrTx$ $(g_2,\bot)))=\LH,$
so containment fails even if the return target itself is public.

The defense from~\cite{arranz25rsb} maps cleanly to the axiomatic layer:
return-table transformation removes the $\tfo$ path to the gadget, so $g_1$
and $g_2$ no longer appear in any legal graph and the unstable observation is
vacuously absent.
The type rules will not change, only the graph family does.

\providecommand{\LatObs}{\ensuremath{\mathsf{LatObs}}}
\providecommand{\TimeTx}{\ensuremath{\mathit{TimeTx}}}
\providecommand{\BaseLat}{\ensuremath{\mathsf{BaseLat}}}
\providecommand{\Gstar}[1]{\ensuremath{\TypeEnv^{*}_{\Graph}(#1)}}
\providecommand{\pair}[2]{\ensuremath{\langle #1, #2\rangle}}
\subsection{Case Study 5: Data-Dependent Latency}
\label{app:latency}

The last case study's channel is not an inter-event
value communication, and the instance contributes only new xstate and
events, never new rules.
A variable-latency instruction, such as integer division or a subnormal
floating-point multiply~\cite{andrysco15subnormal}, leaks its operands
through its execution time. The key observation is that the calculus
already knows this shape of leak. To the type system, an ``address'' is just
a \emph{selector}: a value, computed from operand events and a seed, that
picks which piece of observable microarchitectural state an event touches.
A latency is a selector too: it picks which of the possible execution times
occurred, and it is computed from the same ingredients. So the instance
models the timing of $v$ as the selector of a dedicated event. It gives $v$
one xstate slot (timing is microarchitectural state, like a cache line) and
emits a target-side accessor event $m_v$ touching that slot, whose effective
address \emph{is} $v$'s cycle count: its $\addr$-predecessors are the
operand sources $\src(v)$, its seed is the instance's declared timing
sensitivity ($\LL$ if $v$ is constant-time), and the timing adversary's
probe is the standard culprit $\rfx(m_v,\bot)$. We surface this in timing
vocabulary through derived forms,
\[
\begin{aligned}
  \TimeTx(v,\bot)&\triangleq\AddrTx(m_v,\bot), & 
  \LatObs(v)&\triangleq\AddrObs(m_v), \\
  \BaseLat(v)&\triangleq\BaseAddr(m_v), &&
\end{aligned}
\]
definitions only: no new rule, observation form, or proof obligation. The
ordinary address join then types the channel,
\[
  \AddrTy(m_v) \;=\;
  \BaseAddr(m_v)\;\sqcup\!\!\bigsqcup_{e\,\in\,\src(v)}\!\!\Gstar{e},
\]
reading ``the events that fix how \emph{long} $v$ runs'' where it
elsewhere reads ``the events that fix \emph{where} an access falls.''

Because $m_v$ is an ordinary memory event of the instance, everything
applies as proved: condition~(i) of Definition~\ref{def:adequate} covers its
address functionality, adequacy condition~(ii) its seed, and flow completeness
already checks $\AddrObs(m_v)$ and $\CtrlObs(m_v)$. Like branch events,
$m_v$ carries no $\rf$, $\co$, or $\fr$, so projecting onto ordinary memory
events recovers the MCM. A timing observer simply counts each $m_v$ among
the memory events its observation set covers.

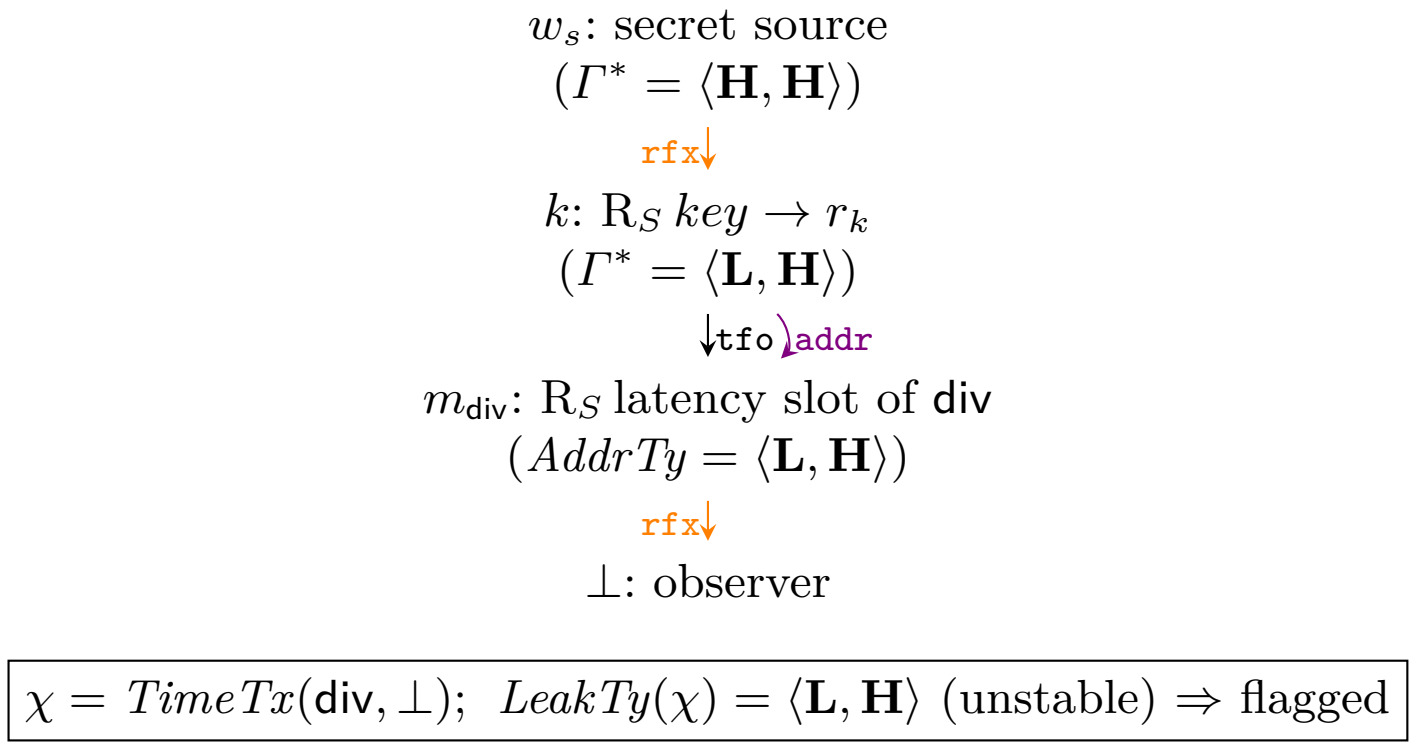
\begin{figure}[!htbp]
\centering
\begin{tikzpicture}[->,>=stealth,shorten >=1pt,auto,node distance=.45cm,font=\footnotesize,
    node/.style={rectangle,draw=none,fill=none,minimum size=1mm}]
    \node[node, align=center] (ws) {$w_s$: secret source\\($\Gamma^*=\HH$)};
    \node[node, align=center] (k)  [below=.32cm of ws] {$k$: R$_S$\,$key \rightarrow r_k$\\($\Gamma^*=\LH$)};
    \node[node, align=center] (mv) [below=.32cm of k] {$m_{\mathsf{div}}$: R$_S$\,latency slot of $\mathsf{div}$\\($\AddrTy=\LH$)};
    \node[node] (bot) [below=.30cm of mv] {$\bot$: observer};
    \node[node, align=center, draw=black, inner sep=3pt] (obs) [below=.30cm of bot]
        {$\chi=\TimeTx(\mathsf{div},\bot)$;\; $\LeakTy(\chi)=\LH$ (unstable) $\Rightarrow$ flagged};
    \path[every node/.style={font=\sffamily\scriptsize, fill=none, inner sep=1.2pt}]
        (ws) edge [orange, left] node {$\rfx$} (k)
        (k)  edge [right] node {$\tfo$} (mv)
        (k)  edge [violet, bend left=45, right] node {$\addr$} (mv)
        (mv) edge [orange, left] node {$\rfx$} (bot)
        ;
\end{tikzpicture}
\caption{Data-dependent latency. The accessor event $m_{\mathsf{div}}$ has the
divider's latency as its effective address, so the transient secret $k$ gives
$\AddrTy(m_{\mathsf{div}})=\LH$.}
\label{fig:app-latency}
\end{figure}

\paragraph*{Example} Consider a transiently loaded secret $k$
($\Gstar{k}=\pair{\Low}{\High}$) used only in $q=k/x$ with $x$ public, where
$q$ is never stored, branched upon, or used as an address. No other
observation arises, yet the division's timing depends on $k$: with
$\src(\mathsf{div})=\{k\}$ and $\BaseLat(\mathsf{div})=\LL$,
\[
  \AddrTy(m_{\mathsf{div}})=\BaseLat(\mathsf{div})\sqcup\Gstar{k}
  =\pair{\Low}{\High}
\]
is unstable and thus flagged. Latency is therefore a distinct channel,
observable exactly when the other observations are absent. Blinding
the divisor discharges $\AddrObs(m_{\mathsf{div}})$ to $\LL$, a refinement
fact (Sec.~\ref{sec:refinement}) analogous to $\phi_{\mathrm{slh}}$
lowering an address. A constant-time divide mode makes the instance omit
$m_{\mathsf{div}}$ altogether, and the channel disappears from the graph
family, just as return-table hardening removes the RSB $\tfo$ path in
Sec.~\ref{sec:rsb-case}.

\FloatBarrier
\section{Implementation and Comparison}
\label{sec:impl}

\begin{table}[t]
\caption{Comparison on the Kocher litmus suites and cryptographic code.
Kocher rows report transmitter counts (number of test cases in parentheses); crypto
rows report leaks found, with analysis time for this work. ``---'': the tool
did not terminate. N/A: transmitter counts not reported (Kocher);
not run (\texttt{tea}).}
\label{tab:cmp}
\centering\footnotesize\setlength{\tabcolsep}{4pt}\renewcommand{\arraystretch}{1.2}
\begin{tabularx}{\linewidth}{@{}>{\RaggedRight\arraybackslash}X*{3}{>{\Centering\arraybackslash}p{.20\linewidth}}@{}}
\toprule
 & \textbf{Clou (SMT)} & \textbf{This work} & \textbf{Pitchfork}\\
\midrule
Analysis                 & per-trans. SMT & linear typing & symbolic exec.\\
Missed leaks (Kocher)    & 0 & 0 & 0\\
Transmitters \textsc{pht} (15) & 14 & 14 & N/A\\
Transmitters \textsc{stl} (13) & 16 & 32 & N/A\\
\texttt{tea}             & 0 & 0(<1s) & N/A\\
Salsa20 (crypto)         & 0 & 0 (1\,s) & out of memory\\
Poly1305 (crypto)        & --- & 0 (1\,s) & out of memory\\
\bottomrule
\end{tabularx}
\end{table}

We implement the type system on top of Clou~\cite{mosier22lcm}, reusing its
C/LLVM front-end and alias analysis and replacing only the detection back-end.
Where Clou searches for one candidate transmitter at a time with an SMT
solver, we build a single execution graph per function and type it. Following
the register-eliminated front-end of Sec.~\ref{sec:language}, we promote
stack slots to SSA, so a value spilled and reloaded on the \texttt{-O0} stack
becomes one register rather than a store/load pair whose over-approximate
$\rfx$ sourcing would raise the type of any probe address it feeds. This is
more than an optimization: such pairs are \texttt{-O0} codegen artifacts, not
real forwarding, so removing them deletes store-forwarding edges a na\"ive
graph would misread as speculative secret flow, keeping the analysis tractable
and precise on unrolled code.
The exception is \textsc{stl}, where store forwarding is itself the
vulnerability: a spill/reload pair is then a genuine forward, so we skip
register elimination there.

Constructing $\rf$ and $\rfx$ dominates the cost. Deciding an $\rf$ edge
exactly means checking that no other write to the address intervenes,
$O(n^3)$ over the $O(n^2)$ candidate pairs. We instead retain every
same-address write--read pair in admissible order at $O(1)$ each, giving
$O(n^2)$ graph construction.
Clou's $\rfx$ relates any two accesses to the same cache line. We keep
only the pairs that can carry a value, i.e., a write followed in program order
by a read. In store-bypass runs we seed a load $\LH$ when it may bypass an
earlier store.

We compare against Clou's SMT detector and Pitchfork on three workloads: the
Kocher \textsc{pht}/\textsc{stl} litmus suites, the constant-time cipher
\texttt{tea} and the Salsa20 and Poly1305 cores, and the OpenSSL Spectre
v1/v4 bugs Clou reported~\cite{mosier22lcm}. The claims below are scoped to
these workloads; the superset claim concerns the litmus suites
and \texttt{tea}, where both tools run on identical inputs.
On the Kocher~\textsc{pht}/\textsc{stl} suites and \texttt{tea}, our analysis
reports a \emph{superset} of Clou's address transmitters in our experiments
(Table~\ref{tab:cmp}). Differential fuzzing on ${\sim}9K$ random Spectre-shaped functions finds
in our results every Clou-SMT report whose address depends on a value read
from memory. The few we do not reproduce index an array with the attacker's
input alone.
These are empirical comparisons. On \textsc{pht} we report the same 14
transmitters as the SMT detector. On \textsc{stl} we report 32 to its 16, the
additional ones being accesses addressed through a load that may bypass a
store.
On the OpenSSL Spectre v1/v4 bugs, analysed per function with callees
inlined, our containment check flags the documented transmitter in all seven
affected functions, the v1 index-bypass and v4 store-bypass gadgets, in one
linear pass, each typed $\LH$ with no per-transmitter solver query. On the
five v1 bugs we report 15 of the 17 locations that Clou's SMT detector
reports, the other two being \texttt{-O0} stack reloads that register
elimination removes. On
the two v4 bugs Clou's SMT detector returned no result within five minutes,
whereas our pass takes about 12\,s on each. The seventh
function, \texttt{\small EVP\_PKEY\_asn1\_get0}, only returns the
out-of-bounds value, so it is analysed from its in-library caller
\texttt{\small EVP\_PKEY\_asn1\_find\_str}, where the transmitter lies.

Against Pitchfork~\cite{cauligi20ctfoundations} on identical Kocher sources we
agree on 16 of 17 gadgets, no missed leak either side; the one divergence (a
ternary that is a branch in unoptimised IR but a \texttt{cmov} in the binary)
is an IR-vs-binary artefact. Register elimination also makes crypto tractable
and precise: Poly1305 is analysed in 1\,s and the Salsa20 core in full, both
correctly leak-free. Pitchfork is skipped for \texttt{tea} and the
OpenSSL bugs, as each requires a hand-written binary-level symbolic harness
and several bug sites lack callable symbols.

The difference shows what each tool reports. Clou
classifies leakage via its transmitter taxonomy and reports feasible,
attacker-universal ones. Our containment check verifies the observer's
observation set (Sec.~\ref{sec:cache-observer}), the effective address of
\emph{every} memory event, so it also flags the accesses feeding a transmitter
and the addresses computed from a load that may bypass a store, which
Clou's universality filter discards.

\FloatBarrier
\section{Discussion}
\label{sec:discussion}

\paragraph{Speculation window and scalability.}
Any speculation bound must be specified and justified by graph
coverage (Definition~\ref{def:adequate}). Proposition~\ref{prop:mono}
covers edge and fact refinement, not window bounds.
Inlining calls and bounded loop unrolling produce finite, loop-free
graphs for refinement checks (Sec.~\ref{sec:refinement}).
Event typing needs only a finite graph, computing a least fixed point
over Horn clauses. Loop summarization would require re-establishing
graph coverage and remains future work.
The implementation enumerates $O(n^2)$ candidate communication
pairs for $n$ generated events (Sec.~\ref{sec:impl}). Modular analysis
across calls could improve scalability beyond unrolled cryptographic
kernels but is not pursued here.

\paragraph{Extending the vocabulary.}

The framework covers channels expressible as deviations between
architectural $\rf/\co/\fr$ and target $\rfx/\cox/\frx$ edges with transient
events reachable via $\tfo$: branch misspeculation
(Spectre-v1, v1.1), store bypass (Spectre-v4), RSB poisoning, silent stores,
and hardware prefetchers~\cite{mosier22lcm,vicarte21pandora}. We \emph{sketch}
extensions for channels partly outside this scope. %

\paragraph{Single-event timing and value prediction.}
Data-dependent latency (division, subnormal floating
point~\cite{andrysco15subnormal}) is not inter-event communication. The
instance represents it by a dedicated accessor event whose effective address is the
instruction's latency. Joining its operand-sensitivity seed with
$\addr$-predecessors' types reuses the address rules and containment check
(Sec.~\ref{app:latency}). Value prediction~\cite{sakalis20selective}
(Appendix~\ref{app:other-channels}),
where a predicted value may encode a secret, supplies a distinguished source
to \textsc{T-RFX} via a hardware-specific base label. Both require a
per-microarchitecture LCM instance supplying the new base labels.

\paragraph{Privilege and cross-core channels.}
Spectre-v3a and KASLR bypass~\cite{gruss17kaslr} fit the existing vocabulary:
privileged transient reads are target-only events with $\BaseVal(e)=\LH$, like
RSB gadget $g_1$; only the LCM contract must specify which are $\tfo$-reachable.
Cross-core cache channels (Flush+Reload, Prime+Probe) use multi-core LCM
graphs~\cite{mosier22lcm}, whose $\rfx/\cox/\frx$ relate events across threads;
the observer interface would export cross-thread transmitter pairs, and
containment would quantify over observer pairs.
The \emph{event rules are unchanged}: extensions add observation names,
base-label families, or observer-interface conventions at the LCM/type-layer boundary.
Physical-access channels (power traces, EM emanation) need a richer lattice and
remain future work.

\section{Related Work}
\label{sec:related}

\paragraph{Axiomatic foundations.}
Alglave et al.~\cite{alglave14herdingcats,alglave:dsotf,alglave:diy} established the
axiomatic memory-consistency framework we build on.
Mosier et al.~\cite{mosier22lcm} lift it to security with LCMs---axiomatic contracts
characterizing microarchitectural leakage via deviations between architectural and
target communication relations---and contribute the transmitter taxonomy and
non-interference predicates that structure our background.
Our contribution relative to LCMs is the type layer: the axiomatic layer identifies
\emph{where} leakage occurs; our calculus classifies \emph{what} is leaked and to what degree.
Ponce de León and Kinder~\cite{cat-spectre} model speculative attacks in the same
axiomatic style, but capture attack shapes rather than classify confidentiality. %

\paragraph{Operational contracts and semantics.}
Guarnieri et al.~\cite{guarnieri21contracts} define hardware-software contracts
for secure speculation via an operational semantics. Their observer-export idea
aligns with our $\view_O$, but translating it to our setting requires showing
their observation semantics is soundly approximated by an LCM graph family.
Guanciale et al.~\cite{guanciale20inspectre}  verify hardware-level
mitigations against a microarchitecture-specific operational model. Our
framework is instead parameterized by the LCM.
Cheang et al.~\cite{cheang19speculation} propose secure speculation conditions
over an operational processor model.

\paragraph{Program analysis tools.}
Scam-V~\cite{scamv,scamv:buiras2021} and Spectector~\cite{guarnieri20spectector} detect Spectre-v1 leaks using symbolic
execution over a speculative operational semantics Spectector
introduces speculative noninterference (SNI), which motivates the
architectural baseline of our containment policy
(Sec.~\ref{sec:security}).
Pitchfork~\cite{cauligi20ctfoundations} extends this to Spectre-v1/v1.1/v4 and
introduces speculative constant-time (SCT); its v4 handling is later found
unsound~\cite{daniel21haunted}.
BinsecRel~\cite{daniel21haunted} repairs this via relational
symbolic execution and scales better than Pitchfork on real crypto code.
Mosier et al.~\cite{mosier24serberus} (Serberus) analyze and repair Spectre
vulnerabilities in compiled code, building on the LCM contract perspective.
Closest in aim is the work of Fabian et
al.~\cite{fabian22combinations}, who detect leaks under \emph{combinations}
of speculation mechanisms (branch, store-bypass, return) in one framework by
composing operational speculative semantics and checking SNI symbolically.
We share the goal of avoiding a new analysis per mechanism; the means
differ. They compose semantics and retain a symbolic semantic check; we fix
a static type calculus and compose at the axiomatic layer, where a
combination of mechanisms is simply a graph family admitting both kinds of
$\rfx$ and $\tfo$ edges. The two are complementary: their symbolic checks
are a natural source of refinement facts for ours.
All of these tools are operationally grounded; our framework is complementary,
providing a reusable static type layer rather than a model-checking engine.

\paragraph{Type systems for speculative leakage.}
Blade~\cite{vassena21blade} eliminates Spectre-v1 leakage via a static
type system with transient/stable classification, roughly corresponding to our
$\LH$/$\LL$/$\HH$ types; its sink analysis corresponds to our observation
typing via $\addr$ edges.
The key difference is that Blade is specialized to one channel and one
operational semantics, but our calculus is parameterized by the LCM
instance.
Shivakumar et al.~\cite{shivakumar23typing} give a value-dependent type system
for Jasmin targeting Spectre-v1. Arranz Olmos et al.~\cite{arranz25rsb} extend
this to Spectre-RSB with new type-state machinery.
Both are channel-specific. Covering a new channel requires a new operational
semantics and new typing rules, whereas we externalize
channel-specificity into the LCM instance.

\paragraph{Information-flow control, and why a type system.}
The lattice-based IFC discipline traces to Denning and
Denning~\cite{denning77} and Volpano et al.~\cite{volpano96}. Taint
tracking has been applied directly to Spectre: oo7~\cite{wang21oo7} finds
Spectre-v1 gadgets by propagating attacker-controlled taint through binary
code along a fixed gadget pattern (a tainted branch followed by a tainted
access). Our event rules deliberately form a taint discipline of
comparable simplicity. Our contribution
instantiates the value/observation split for axiomatic execution graphs with a
\emph{pair-valued} lattice tracking the architectural/target asymmetry LCMs
introduce. This is what a plain taint-reachability query, oo7's
included, cannot express:
single-bit reachability over $\rf/\rfx/\data/\addr$ can flag that a secret reaches an
observation, but not the $\ty{\Low}{\High}$ distinction---architecturally public
yet target-secret--that \emph{is} the containment criterion. The two-component
type separates ``the value is public but its address leaks''
($\TypeEnv^*(6_S){=}\LL$ while $\AddrTy(6_S){=}\LH$) from ``the value itself is
secret,'' a distinction reachability collapses. The pair-type invariant
$\ell_A\sqsubseteq\ell_T$ and its refinement algebra are likewise typing
notions, not reachability ones.\looseness=-1

\section{Conclusion}
\label{sec:conclusion}

We have presented a value-flow type system for axiomatic leakage
containment models, mechanized its metatheory in Isabelle/HOL, and implemented
it on top of the Clou LCM analysis tool. The type
system is formulated directly over axiomatic semantics. The two-layer
design--event types for values, observation types for distinguishable
quantities--keeps the typing calculus invariant across channels while confining
channel-specific modeling to the execution-graph instances and observer
interface. Several further channels 
appear reachable by targeted observation-layer extensions that leave the core
calculus untouched. Formalizing them, and automating the refinement fact
channel, are left for future work.\looseness=-1

\subsubsection*{Acknowledgments.} The author thanks Siyao Liu for working on the early draft of this work. 
This work has been partially supported
by the Wallenberg AI, Autonomous Systems and Software Program (WASP) funded by the Knut and Alice Wallenberg Foundation,
and by a gift from Intel and Amazon.

\FloatBarrier
\bibliographystyle{splncs03}
\bibliography{refs}

\appendix
\providecommand{\LatObs}{\ensuremath{\mathsf{LatObs}}}
\providecommand{\TimeTx}{\ensuremath{\mathit{TimeTx}}}
\providecommand{\BaseLat}{\ensuremath{\mathsf{BaseLat}}}
\providecommand{\BasePred}{\ensuremath{\mathsf{BasePred}}}
\providecommand{\Gstar}[1]{\ensuremath{\TypeEnv^{*}_{\Graph}(#1)}}
\providecommand{\pair}[2]{\ensuremath{\langle #1, #2\rangle}}

\setlength{\textfloatsep}{8pt plus 1pt minus 1pt}
\setlength{\intextsep}{6pt plus 1pt minus 1pt}
\setlength{\abovedisplayskip}{6pt plus 2pt minus 2pt}
\setlength{\belowdisplayskip}{6pt plus 2pt minus 2pt}
\setlength{\abovedisplayshortskip}{3pt plus 1pt}
\setlength{\belowdisplayshortskip}{4pt plus 1pt minus 1pt}
\section{Modeling further channels by instance extension}
\label{app:other-channels}

Containment is parameterized by the LCM instance: which events, edges, base
labels, and observations a microarchitecture exposes
(Sec.~\ref{sec:background}). A channel that is not an inter-event
value communication is still captured \emph{inside} this vocabulary: the
instance contributes new xstate and new events, never new rules.
Data-dependent latency (Sec.~\ref{app:latency}) is one such channel.
Value prediction is another. It enters as a distinguished transient
\emph{source} that the existing \textsc{T-RFX} rule already
propagates, and it is inert until a per-microarchitecture instance
populates the new base labels.

\subsection{Value prediction}
\label{app:valpred}

A value predictor supplies a value for an event $e$ on the transient path. A
context-based predictor may return a value that \emph{encodes a
secret}~\cite{sakalis20selective}. This is a new transient \emph{source}, not a new
rule. The instance adds, for each predicted event $e$, a distinguished predictor
event $p_e$ with a hardware-based label
$\BaseVal(p_e)=\BasePred(p_e)=\pair{\Low}{\High}$, the prediction is
architecturally absent yet transiently secret-bearing, and an $\rfx$ edge
$(p_e,e)$. The existing \textsc{T-RFX} rule then does the work
when $e$'s architectural component is $\Low$:\looseness=-1
\[
  \infer[\textsc{T-RFX}]{\vdash_{\SemT} e:\High}{(p_e,e)\in\rfx \quad \vdash_{\SemT} p_e:\High}
  \quad\Longrightarrow\quad
  \Gstar{e}=\pair{\Low}{\High}.
\]
Downstream address, store, and predicate observations inherit target-side
$\High$ through the unchanged rules; they are unstable when their architectural
components remain $\Low$. The
type system and the containment check are untouched, only graph construction gains
predictor sources and their base labels.

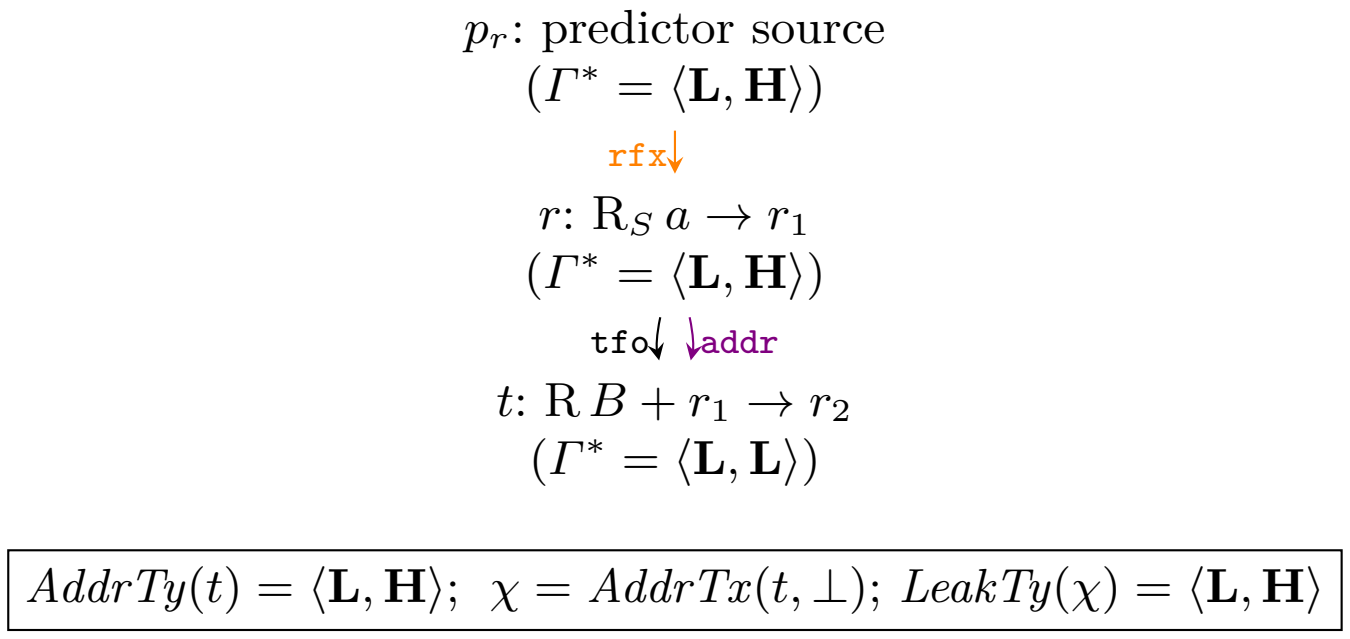
\begin{figure}[!htbp]
\centering
\begin{tikzpicture}[->,>=stealth,shorten >=1pt,auto,node distance=.45cm,font=\footnotesize,
    node/.style={rectangle,draw=none,fill=none,minimum size=1mm}]
    \node[node, align=center] (p) {$p_r$: predictor source\\($\Gamma^*=\LH$)};
    \node[node, align=center] (r) [below=.32cm of p] {$r$: R$_S\,a \rightarrow r_1$\\($\Gamma^*=\LH$)};
    \node[node, align=center] (t) [below=.32cm of r] {$t$: R\,$B+r_1 \rightarrow r_2$\\($\Gamma^*=\LL$)};
    \node[node, align=center, draw=black, inner sep=3pt] (obs) [below=.30cm of t]
        {$\AddrTy(t)=\LH$;\; $\chi=\AddrTx(t,\bot)$; $\LeakTy(\chi)=\LH$};
    \path[every node/.style={font=\sffamily\scriptsize, fill=none, inner sep=1.2pt}]
        (p) edge [orange, left] node {$\rfx$} (r)
        (r) edge [violet, bend left=12, right] node {$\addr$} (t)
        (r) edge [bend right=12, left]  node {$\tfo$} (t)
        ;
\end{tikzpicture}
\caption{Value prediction. The predictor source $p_r$ feeds the load $r$
through a distinguished $\rfx$ edge, so \textsc{T-RFX} raises $\Gamma^*(r)=\LH$;
rule (D-Addr) lifts that type to the probe address, so $\AddrTy(t)=\LH$ is unstable
and the transmitter $\chi$ violates containment. No rule changes, only the source $p_r$ and its
$\rfx$ edge are added.}
\label{fig:app-valpred}
\end{figure}

\paragraph*{Example} Concretely (Fig.~\ref{fig:app-valpred}), a load $r$ whose
result indexes a table ($B[r_1]$) is value-predicted by $p_r$ with
$\BasePred(p_r)=\pair{\Low}{\High}$. The edge $(p_r,r)\in\rfx$ gives
$\Gstar{r}=\pair{\Low}{\High}$ by \textsc{T-RFX}, so
$\ObsTy_{\Graph}(\AddrObs(t))=\pair{\Low}{\High}$: flagged,
capturing the predicted-value leak.

Both extensions are instance-supplied \emph{events} with base labels:
an accessor $m_v$ whose address is a latency (surfaced through the derived
family $\TimeTx$), a source $p_e$ whose value is a prediction. The calculus supplies the propagation and the stability check
unchanged; the instance supplies which instructions are latency-variable or
value-predicted and with what residual sensitivity.

\section{Mechanization Details and Trusted Base}
\label{app:mechanization}

\paragraph*{Formalization and least typing}
The development formalizes the lattice, execution graphs, event and
observation typing, refinement, and containment.
Under \texttt{wf\_base}, \texttt{least\_typing\_\allowbreak invariant}
establishes the pair invariant.
The theorems \texttt{gamma\_star\_\allowbreak solution},
\texttt{gamma\_star\_\allowbreak least}, and
\texttt{gamma\_star\_\allowbreak unique\_least} establish that
$\Gamma^{*}$ is the unique least solution of the seed and propagation
constraints, without requiring finite or acyclic graphs.
Observation-type invariants and both monotonicity results of
Proposition~\ref{prop:mono} are also mechanized.

\paragraph*{Conditional soundness}
The locale \texttt{lcm\_aspect\_semantics} expresses the adequacy
assumptions, including payload divergence mediated by an event's
own address or guard.
A lexicographic induction over fetch order and aspect rank proves
\texttt{thm1\_label\_\allowbreak level}: under containment, any checked
divergence has a diverging checked observation with architectural
component \texttt{High}.
The theorem \texttt{thm1\_sct} excludes checked divergence when every
checked architectural component is \texttt{Low}.

\paragraph*{Execution records and cache observations}
Execution records provide payloads, addresses, predicates, and
execution flags. The formalization relates field inequalities to
observation divergence and proves observer coverage for cache-line
traces over a shared event list.
The theorem \texttt{cache\_SCT\_from\_\allowbreak adequacy} establishes
SCT for an execution set and a supplied low-equivalence relation,
under pairwise adequacy, coverage, containment, and architectural
$\Low$ checked observations.
An identity-table instance demonstrates same-event address mediation;
a safe family proves equal cache traces despite internal secret
variation.
The theory \texttt{LCM\_Merged} adds rules that propagate address and
guard sensitivity into event values and proves that they type every address
and guard observation $\LL$ exactly when the rules of Sec.~\ref{sec:typing}
do.

\paragraph*{Trusted components}
Correspondence between operational or hardware executions and the
records, graph and seed generation, model adequacy, refinement-fact
discharge, and the hand-written LLVM pass remain trusted.
These obligations include justifying event alignment and the supplied
low-equivalence relation.
The cache model describes access traces, not cache-state evolution
or execution time.
Refinement facts require exact primitive-observation equality:
single-cache-line confinement alone does not justify address facts
\revc{(Sec.~\ref{sec:refinement})},
as a mechanized table-lookup example demonstrates.
The LLVM pass is neither extracted nor verified; differential fuzzing
(Sec.~\ref{sec:impl}) provides empirical pipeline evidence.

\end{document}